\documentclass[11pt,a4paper]{article}
\usepackage{fullpage} %
\usepackage[yyyymmdd,hhmmss]{datetime}
\makeatletter
\def\snap@skip#1#2#3#4#5#6#7#8#9{\snap@skipb}
\def\snap@skipb#1#2#3#4#5#6#7{\snap@zone}
\def\snap@zone#1#2\@nil{\if Z#1GMT\else\snap@hm#1#2\@nil\fi}
\def\snap@hm#1#2#3'#4#5'#6\@nil{\ifnum#2#3#4#5=0 GMT\else GMT#1#2#3:#4#5\fi}
\newcommand*\snapshotzone{%
  \ifdefined\pdfcreationdate\expandafter\snap@skip\pdfcreationdate Z\@nil
  \else\ifdefined\pdffeedback\expandafter\expandafter\expandafter\snap@skip\pdffeedback creationdate Z\@nil
  \else GMT\fi\fi}
\makeatother
\usepackage{amsmath,amsfonts,amssymb,amsthm,enumerate,bm,xcolor,ifthen}
\usepackage{microtype}
\usepackage{tikz}
\usetikzlibrary{arrows,arrows.meta,shapes,positioning}
\usepackage[colorlinks=true,
    hyperfootnotes=false,
    linkcolor={red!50!black},
    citecolor={blue!60!black},
    urlcolor={blue!90!black},
    raiselinks=false]{hyperref}
\makeatletter
\def\HyPsd@CatcodeWarning#1{}
\makeatother
\newif\ifaiappendix
\aiappendixfalse
\newif\ifipsappendix
\ipsappendixtrue
\ifaiappendix\else\ipsappendixfalse\fi %
\newtheorem{theorem}{Theorem}[section]
\newtheorem{lemma}[theorem]{Lemma}
\newtheorem{corollary}[theorem]{Corollary}
\newtheorem{proposition}[theorem]{Proposition}
\newtheorem*{theoremcopyx}{\theoremcopyname\ ({\rm Theorem~{\theoremcopynumber} below})}
\newcommand{\theoremcopynumber}{}
\newcommand{\theoremcopyname}{Theorem}
\newenvironment{theoremcopy}[2][Theorem]{\renewcommand{\theoremcopyname}{#1}\renewcommand{\theoremcopynumber}{\ref*{#2}}\begin{theoremcopyx}}{\end{theoremcopyx}}
\theoremstyle{definition}
\newtheorem{definition}[theorem]{Definition}
\theoremstyle{remark}
\newtheorem{remark}[theorem]{Remark}

\newtheorem{example}[theorem]{Example}
\renewcommand{\log}{\mathop{\text{\rm{log}}}\nolimits} %
\newcommand{\poly}{\text{\rm{poly}}} %
\newcommand{\clip}{\text{\rm{clip}}}
\newcommand{\vx}{\overline{x}}

\newcommand{\vl}{\overline{l}}
\newcommand{\trns}[1]{\left[#1\right]}
\newcommand{\rtrns}[1]{\left\{#1\right\}}
\definecolor{deepblue}{RGB}{0, 0, 120}

\newcommand{\true}{\texttt{true}}

\newcommand{\QQ}{\mathbb{Q}}
\newcommand{\QQi}{\mathbb{Q}_\infty}
\newcommand{\ZZ}{\mathbb{Z}}
\newcommand{\NN}{\mathbb{N}}
\newcommand{\eqp}{\equiv_{\mathrm{p}}}
\newcommand{\fancy}[1]{\textnormal{\texttt{#1}}}
\DeclareRobustCommand{\rulename}[1]{\ifmmode(#1)\else{\upshape(#1)}\fi}
\newcommand{\tWEAK}{\fancy{WEAK}}
\newcommand{\WEAK}{\rulename{\tWEAK}}
\newcommand{\tBOOL}{\fancy{BOOL}}
\newcommand{\BOOL}{\rulename{\tBOOL}}
\newcommand{\tSUMtr}{\ensuremath{\fancy{$\odot$RES}}}
\newcommand{\SUMtr}{\rulename{\tSUMtr}}
\newcommand{\tSUMlp}{\ensuremath{\fancy{+RES}}}
\newcommand{\SUMlp}{\rulename{\tSUMlp}}
\newcommand{\tRO}{\fancy{RO}}
\newcommand{\RO}{\rulename{\tRO}}
\newcommand{\tINT}{\fancy{INT}}
\newcommand{\INT}{\rulename{\tINT}}
\newcommand{\ureslp}{\fancy{Res(LP$^{*}$)}}
\newcommand{\urescp}{\fancy{Res(CP$^{*}$)}}

\newcommand{\reslp}{\fancy{Res(LP)}}

\newcommand{\rescp}{\fancy{Res(CP)}}

\newcommand{\cp}{\fancy{CP}}
\newcommand{\ucp}{\fancy{CP$^{*}$}}
\newcommand{\lnp}{\fancy{L\&P}}
\newcommand{\ulnp}{\fancy{L\&P$^{*}$}}
\newcommand{\LS}{\fancy{LS}}
\newcommand{\uLS}{\fancy{LS$^{*}$}}
\newcommand{\LSd}{\fancy{LS$^d$}}
\newcommand{\Thd}{\fancy{Th($d$)}}
\newcommand{\delayproofs}[1]{We delay full proofs to future revisions of this paper or to our future papers, when these findings get a better motivation for their accurate exposition.\ifaiappendix\footnote{{\hypersetup{linkcolor=green!50!black}\color{green!50!black}See #1 in the Appendix.}}\fi}

\newcommand{\reslin}{\fancy{Res(Lin)}}
\newcommand{\dualpc}{\ensuremath{\fancy{MP-PCR}}}
\newcommand{\treedualpc}{\ensuremath{\fancy{treelike MP-PCR}}}

\newcommand{\dualpcres}{\ensuremath{\fancy{MP-PCR+\SUMtr}}}
\newcommand{\dualns}{\fancy{MP-NSR}}
\newcommand{\mpns}{\fancy{MP-NS}}
\newcommand{\mppc}{\fancy{MP-PC}}

\newcommand{\resk}{\ensuremath{\fancy{Res($k$)}}}
\newcommand{\restwo}{\ensuremath{\fancy{Res(2)}}}
\newcommand{\resinfty}{\ensuremath{\fancy{Res($\infty$)}}}
\newcommand{\resplus}{\ensuremath{\fancy{Res($\oplus$)}}}
\newcommand{\PHP}{\ensuremath{\fancy{PHP}}}
\newcommand\lrule[2]{{\frac{#1}{#2}}}
\newcommand\axiom[1]{\lrule{\emptyset}{#1}}
\renewcommand{\le}{\leqslant}
\renewcommand{\ge}{\geqslant}

\mathchardef\standardl=\mathcode`l
\mathcode`l=\ell
\title{Eliminating rounding and tropical resolution:\\ Min-plus PCR, Res(LP), and Res(CP) are polynomially equivalent\thanks{Department of Computer Science,
Ariel University, Israel.
Email: {\mathcode`l=\standardl\url{edwardh@ariel.ac.il}, \url{dmitrybsluch@gmail.com}}. This research was supported by The Israel Science Foundation (grant No. 1645/26). The research of Edward A. Hirsch was conducted with the support of the State of Israel, the Ministry of Immigrant Absorption, and the Center for the Absorption of Scientists.}\ifaiappendix{}\\\textcolor{red}{\tt An early private draft. Please do not distribute}\fi}
\author{Edward A. Hirsch
\and
Dmitrii Sluch%
}
\date{December 21, 2026}

\begin{document}

\maketitle

\begin{abstract}
Kraj\'{\i}\v{c}ek's proof system {\rescp} \cite{Kra98} and its subsystem {\reslp} \cite{HK06} reason about disjunctions of linear inequalities.
With coefficients written in unary, the two systems are known to be polynomially equivalent,
and their daglike versions are the current ``frontier'' for lower bounds:
no superpolynomial lower bounds for formulas in CNF are known for them, while such bounds are known for weaker systems such as treelike {\rescp} and {\resk}.
Proof systems based on tropical (min-plus) arithmetic were introduced in \cite{AGH25}, where it was shown that the dynamic system {\dualpc},
augmented with a tropical resolution rule, is polynomially equivalent to {\reslp}; whether this rule can be eliminated remained open.

We show that the tropical resolution rule can be derived in daglike {\dualpc} at a polynomial cost,
and that, for formulas in CNF, daglike {\dualpc}, {\reslp} and {\rescp} are polynomially equivalent,
both when all numbers are written in unary and when they are written in binary.
Thus proving lower bounds for unary daglike {\rescp} is the same problem as proving lower bounds for an algebraic proof system over the min-plus semiring, which makes the \emph{algebraic-style} {\dualpc} system a ``frontier'' proof system for superpolynomial lower bounds
(we prove lower bounds for daglike tropical refutations of systems of min-plus inequalities, but
without the Boolean axioms, and for daglike {\rescp} refutations of CNFs without the Boolean box axioms).
It also means that the rounding rule and the integer splits of daglike {\rescp} can be replaced
by a simple $x=0\lor x=1$ splitting
also in the binary setting.
\end{abstract}

{\small
\par\vspace{3.25ex plus 1ex minus .2ex}\noindent{\bfseries Research logic and AI usage.}\hspace{1em}Tropical proofs \cite{AGH25} and {\reslp} \cite{HK06} have been suggested as an approach to lower bounds for {\rescp} in earlier papers co-authored by the first author of this paper. The question about static tropical proofs has been resolved in the master's thesis of the second author earlier this year and published recently in \cite{HS26}.

We have long discussed the proofs with various versions of ChatGPT, which received private extended copies of our preprints providing ideas for further research, as well as sketches and proofs of miscellaneous statements that did not make it into our earlier papers. After ChatGPT came up with its results, GPT-6.2 Astra composed a draft using these findings as well as our earlier drafts. While further editing this draft and our additional material, we also communicated extensively with Claude Opus 5.5, and our drafts were also reviewed by several Gemini models as well as a newer version of ChatGPT-Pro.

The final text\ is due to the authors, who in particular checked all proofs and take full responsibility for each and every part of the paper.

\par}

\pagebreak
{\small\tableofcontents}

\section{Introduction}
A propositional proof system can be thought of as a polynomial-time verifier of proofs of the unsatisfiability of Boolean formulas in conjunctive normal form (CNF) \cite{CR79}. Cook--Reckhow's program in this area is to prove superpolynomial lower bounds on the size of proofs in stronger and stronger proof systems.
In this paper we connect two families of proof systems that lie at the current frontier of this program:
systems that reason about disjunctions of linear inequalities, and systems based on tropical (min-plus) arithmetic.

\subsection{Proof systems working with linear inequalities}\label{sec:intro-linear}
Several proof systems motivated by integer programming work with linear inequalities over $0/1$ variables.
The \emph{Cutting Planes} system {\cp} \cite{Gom58,Chv73,CCT87} derives nonnegative linear combinations of inequalities and rounds them (Gomory--Chv\'atal cuts).
The \emph{Lift-and-Project} system {\lnp} \cite{BCC93,Das05,HK06} replaces rounding by an ``algebraic'' case analysis on a single variable,
and the \emph{Lov\'asz--Schrijver} system {\LS} \cite{LS91,Lov94,Pud99} multiplies inequalities by variables, which produces quadratic inequalities (this system can be further generalized to higher degrees \cite{GHP02}).
Exponential lower bounds are known for {\cp} \cite{Pud97} and for {\lnp} \cite{Das05}.
These bounds are based on (monotone) interpolation, 
and more recent lower bounds for {\cp} use lifting theorems \cite{GGKS20,RV25}.

For {\LS}, superpolynomial lower bounds are known for static and treelike proofs of Tseitin formulas \cite{ItsyksonKojevnikov};
for treelike proofs, they also follow from linear rank lower bounds via the size--rank tradeoff of Pitassi and Segerlind \cite{PS12}
(see also \cite[Corollary 16.4.2 and Theorem 16.4.3]{Kra19}).
While we were working on this paper, Itsykson proved a lower bound for daglike {\LS} and some stronger systems based on it \cite{Its};
this does not affect our results, and his results are limited to degree two.
Static versions of these proof systems were introduced in \cite{GHP02} and later rediscovered under other names,
as the Sherali--Adams proof system and, for the version with squares, the Sum-of-Squares proof system (cf.\ \cite[Section 6.7]{Kra19});
these names refer to hierarchies of relaxations in combinatorial optimization \cite{SA90,Las01}
(the first level of the Sherali--Adams hierarchy coincides with the Lov\'asz--Schrijver operator \cite[Remark 8]{Lau03}).
Static proofs without squares multiply the input inequalities by products of literals (``nonnegative juntas'')
and take a nonnegative linear combination \cite{AO19}.
De Oliveira Oliveira and Pudl\'ak proved that {\cp} does not polynomially simulate {\LS} on systems of linear inequalities \cite{OP17}.

Kraj\'{\i}\v{c}ek \cite{Kra98} extended Cutting Planes to disjunctions of inequalities.
His system {\rescp} (also called \fancy{R(CP)}) is the fragment of his first-order calculus \fancy{LK(CP)} without logical connectives and quantifiers \cite[Definition 2.3]{Kra98};
its lines are disjunctions of linear inequalities, and the negation of an inequality is introduced by the integer split axiom $(f-1\ge0)\lor(-f\ge0)$.
Kraj\'{\i}\v{c}ek also introduced the systems {\resk} (originally \fancy{R($k$)}) of resolution over $k$-DNFs \cite{Kra01}; %
exponential lower bounds have been proved for {\restwo} \cite{ABE02} and then for {\resk} for every constant $k$ \cite{SBI04}.
Following Kraj\'{\i}\v{c}ek's idea of putting the lines of any system into disjunctions, \cite{HK06} defined the system {\reslp},
which splits only on the values of Boolean variables, by replacing integer splits with $(x-1\ge0)\lor(-x\ge0)$.
When the coefficients are written in unary, {\reslp} and {\rescp} are polynomially equivalent \cite{HK06} (the simulation can be done by deriving the axiom for integer splits by induction on partial sums).
It was left open whether this simulation extends to binary coefficients. %

Later, the \emph{Stabbing Planes} system was introduced and shown to be equivalent
to treelike {\rescp} \cite{Stabbing};
{\cp} (with coefficients written in binary) quasipolynomially simulates treelike {\rescp} with coefficients written in unary \cite{Stabbing2}.
Exponential lower bounds are known also for treelike {\rescp} with coefficients written in binary \cite{GlasserPfetsch24};
earlier, Kojevnikov proved them for treelike {\rescp} with arbitrary coefficients but few inequalities per line,
for a system of linear inequalities expressing Hall's theorem \cite{Koj07}. %

\emph{For daglike {\rescp} and {\reslp}, however, no superpolynomial lower bounds for CNFs are known, even with coefficients written in unary.}
Monotone feasible interpolation, which gives the lower bounds for {\cp} and {\lnp}, cannot work here:
daglike {\reslp} with coefficients written in unary simulates {\restwo} (and {\resinfty}), 
which does not have the feasible monotone interpolation property \cite{ABE02} %
(cf. \cite[Theorem 18.7.1]{Kra19}); %
for {\rescp}, this was noted by Tzameret (as mentioned in \cite{Koj07}). %
The same holds for interpolation by monotone real circuits, the version that these lower bounds use:
daglike {\reslp} with coefficients written in unary has quasipolynomial-size refutations of clique-colouring formulas
whose interpolating monotone real circuits must have exponential size.
Indeed, with cliques of size $m$ and $m/2$ colours, these formulas require such circuits of exponential size \cite[Section 7]{Pud97},
while in {\restwo} they reduce to the weak pigeonhole principle \cite[Section 18.7]{Kra19},
which has quasipolynomial-size {\resinfty} refutations \cite{MPW02}, \cite[Theorem 11.4.7]{Kra19},
and {\resinfty} is polynomially simulated by daglike {\reslp} with coefficients written in unary \cite[after Definition 2.19]{AGH25}.

As far as we know, every commonly known proof system that is simulated by unary daglike {\reslp} but not known to be equivalent to it has superpolynomial lower bounds for CNFs.
For non-CNF inputs, exponential lower bounds are known for resolution over linear equations over $\QQ$, {\reslin} \cite{RT08}, which polynomially simulates {\reslp} when the integer coefficients are written in unary in both systems \cite{RT08}; Part and Tzameret \cite{PartT21} proved these lower bounds for {\reslin} with coefficients written in binary, for the binary value principle \cite{AGHT}, which is a single linear equation with exponentially large coefficients.
A related proof system {\resplus} (which is {\reslin} over $GF(2)$) was first considered in \cite{IS} and has received much attention since; recently, exponential lower bounds were proved for it \cite{Bra26,AGI+26} and for its extensions \cite{AGI+26}.

Thus daglike {\reslp} with coefficients written in unary (equivalently, daglike {\rescp} with such coefficients) is currently the frontier:
for systems working with disjunctions of linear equations or inequalities,
it is the weakest one for which no superpolynomial lower bounds for CNFs are known.
Kraj\'{\i}\v{c}ek \cite[Section 22.2]{Kra19} called the extension of lower-bound methods to systems like {\rescp} and {\resplus} (his \fancy{R(LIN)})
the most pressing open problem (see also \cite[Section 16.5]{Kra19}); lower bounds for {\resplus} have since been proved, as mentioned above.

\subsection{Tropical proof systems}
Tropical (min-plus) arithmetic uses $\min$ and $+$ as tropical addition $\oplus$ (not to be confused with xor) and tropical multiplication $\odot$, respectively; the scalars in this paper are $\QQ\cup\{+\infty\}$. Thus a tropical polynomial is the minimum of affine functions that have nonnegative integer coefficients (tropical degrees) and a rational constant term (or just $+\infty$).
Tropical circuits (cf.~\cite{Jukna23}) in which a gate may also compute a tropical monomial, with real and possibly negative exponents, of the values of earlier gates
(that is, a real affine combination of them; a negative exponent gives tropical division, which is ordinary subtraction)
are equivalent to neural networks with ReLU gates, up to constant factors in depth and size \cite{HS25},
even though without negative exponents, such circuits can be exponentially weaker \cite{HS27}.
If the exponents (respectively, the weights) are integers, both models compute exactly the tropical rational functions, that is, the differences of two tropical polynomials \cite{ZNL18};
on Boolean inputs, ReLU networks of constant depth and polynomial size compute exactly the functions in $\mathrm{TC}^0$
(the nontrivial inclusion is due to \cite{Maa97}).

The solvability of tropical linear systems and of systems of min-plus linear inequalities is polynomially equivalent to mean-payoff games \cite{AGG12,GrPo15}.
Several tropical versions of Hilbert's Nullstellensatz are known \cite{BE17,GrPo18,JM18,MR18,ABG26}.
Grigoriev and Podolskii \cite{GrPo18} proved an effective min-plus Nullstellensatz:
a system of min-plus polynomial inequalities\footnote{Grigoriev and Podolskii formulated it for systems of min-plus polynomial equations.
In tropical arithmetic, there is not much difference: an inequality $f\le g$ is equivalent to the equation $f\oplus g=f$, and an equation is a pair of inequalities.}
has no solutions if and only if a suitable algebraic combination of its inequalities is contradictory
for a simple syntactic reason (the coefficients of the same monomials on the left- and the right-hand side compare in the wrong way).

Alekseev, Grigoriev and Hirsch \cite{AGH25} used this to define tropical proof systems:
the static system {\mpns}, whose proofs are such contradictory combinations,
and the dynamic system {\mppc}, which derives min-plus inequalities step by step, using minima, multiplication by terms, and transitivity.
For CNFs, they introduce for every Boolean variable $x$ a dual tropical variable $\vx$ (as in the algebraic proof system PCR \cite{ABSRW02}; see also \cite[Section 7.1.4]{Kra19}) and the Boolean axioms $x\odot\vx=1$ and $x\oplus\vx=0$;
the resulting propositional proof systems are {\dualns} and {\dualpc}.
They proved that {\dualns} polynomially simulates resolution and has short proofs of the pigeonhole principle.

The daglike system {\dualpc} can be read through the dictionary between affine functions and tropical terms (Fig.~\ref{fig:dictionary}).
At the common roots of the Boolean axioms, a tropical term $c\odot\bigodot_i x_i^{\odot a_i}\odot\bigodot_i\vx_i^{\odot b_i}$ takes the value $c+\sum_ia_ix_i+\sum_ib_i(1-x_i)$,
and a tropical polynomial takes the minimum of the values of its terms.
Hence a line $p\le q$ says that every term $v$ of $q$ is at least some term $u$ of $p$:
it is a conjunction, over the terms $v$ of $q$, of disjunctions of the linear inequalities $u\le v$.
For example, a clause $l_1\lor\cdots\lor l_k$ is encoded by $1\le l_1\odot\cdots\odot l_k$, that is, by $\sum_il_i\ge1$,
or by $\vl_1\oplus\cdots\oplus\vl_k\le0$, where $\vl$ is the dual of $l$; the latter says that $1-l_i\le0$ for some $i$.
Read in this way, the rules of {\dualpc} resemble those of {\reslp}:
the minimum rule takes the conjunction of two lines, weakening the disjunctions of each by the left-hand terms of the other;
multiplication by a term adds the same affine function to both sides of all inequalities;
and transitivity $p\le h\le r$ eliminates the intermediate polynomial $h$, much like a cut.
Inequalities are added by the tropical product of two lines, a consequence of these rules,
but a product adds every disjunct of one line to every disjunct of the other:
for terms $t,t'$ and a tropical polynomial $f$, the product of $t\oplus f\le0$ and $t'\oplus f\le0$
contains the cross terms $t\odot f$, $f\odot t'$ and $f\odot f$ besides $t\odot t'$,
while adding the two inequalities inside their common context, as {\reslp} does, gives just $(t\odot t')\oplus f\le0$.

One of the goals of \cite{AGH25} was to reformulate {\rescp} or {\reslp} in terms of tropical systems;
however, this was only achieved with an additional \emph{tropical resolution rule} {\SUMtr},
which derives $(t\odot t')\oplus f\le0$ from $t\oplus f\le0$ and $t'\oplus f\le0$:
the counterpart of the addition of two inequalities inside a common disjunction.
With this rule, {\dualpc} was shown to be polynomially equivalent to {\reslp} \cite[Corollary 5.5]{AGH25}.\footnote{We use the numbering of the full version of \cite{AGH25}.}
It was also shown that {\SUMtr} cannot be simulated by a single algebraic combination \cite[Theorem 7.5]{AGH25}
and asked whether {\dualpc} without this rule is polynomially equivalent to {\reslp}.
They 
proved that {\dualns} and treelike {\dualpc} are polynomially equivalent to each other, for unary as well as binary numbers \cite[Theorem 4.1]{AGH25}.
Then \cite{HS26} proved that, for CNFs, the unary and the binary versions of these systems are polynomially equivalent and
are polynomially simulated by unary {\cp} and unary {\lnp}; in particular, exponential lower bounds for CNFs hold for them.
In the converse direction, they showed that binary daglike {\dualpc} polynomially simulates {\lnp}, and also {\cp} if certain division axioms are added.

\subsection{Our results}
\paragraph{The equivalence.} Our main result shows that the tropical resolution rule is not needed for {\dualpc} to be equivalent to {\rescp} (by default, we mean daglike systems). Moreover, the rounding rule and integer splits are also not needed (can be replaced by Boolean splits) for {\rescp} in order to be equivalent to these systems (for unary coefficients, this was known \cite{HK06}; we prove it also for binary coefficients).

\begin{theoremcopy}[Main Theorem, informally]{th:equiv}
For formulas in CNF: %
\begin{enumerate}
\item With numbers written in unary, {\dualpc}, {\reslp} and {\rescp} are polynomially equivalent.
\item With numbers written in binary, {\dualpc}, {\reslp} and {\rescp} are polynomially equivalent.
\end{enumerate}
\end{theoremcopy}
This answers the question that was left open in \cite{AGH25}: {\dualpc} is not weaker than {\reslp}.
It also answers the question left open in \cite{HK06}: the polynomial equivalence of {\reslp} and {\rescp} holds also for binary coefficients. %
It subsumes the simulations of {\lnp} and {\cp} in binary daglike {\dualpc} of \cite{HS26}; in particular, additional division axioms are not needed to simulate {\cp}. %
Most importantly, proving lower bounds for unary daglike {\rescp} becomes equivalent to proving lower bounds for an \emph{algebraic} proof system over the min-plus semiring,
which gives access to the methods of tropical mathematics.
In the non-Boolean setting, we prove exponential lower bounds for daglike refutations in {\mppc} with the coefficients or the exponents written in unary (Theorem~\ref{th:telescope})
and for daglike {\rescp} refutations of CNFs without the Boolean box axioms (Theorem~\ref{th:nobox}).

\smallskip
For treelike proofs, it is open whether {\reslp} polynomially simulates {\rescp};
a balanced version of the case analysis gives a quasipolynomial simulation (Proposition~\ref{prop:tree-int}).
Treelike {\dualpc} is polynomially simulated by unary {\cp} \cite[Corollary 4.4]{HS26},
hence by unary treelike {\rescp} \cite[Theorems 9, 10 and 12]{Stabbing}, and quasipolynomially by unary treelike {\reslp};
whether {\dualns} simulates even unary treelike {\cp} was left open in \cite{HS26}.

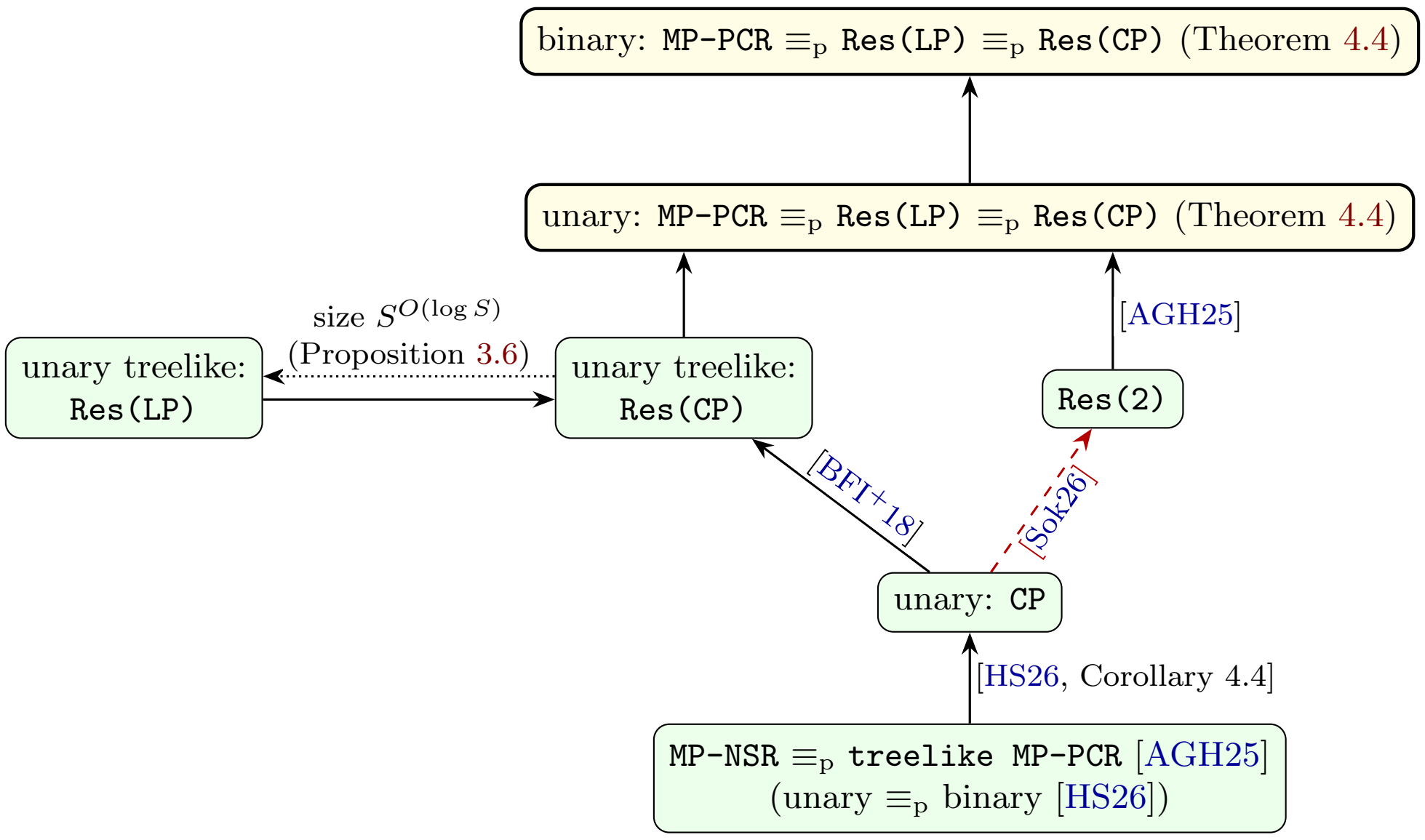
\begin{figure}[th]
\centering
\begin{tikzpicture}[
  frontier/.style={draw, rounded corners, fill=yellow!12, inner sep=4pt, align=center, font=\footnotesize, thick},
  known/.style={draw, rounded corners, fill=green!8, inner sep=4pt, align=center, font=\footnotesize},
  sim/.style={->, >=Stealth, semithick},
  sep/.style={->, >=Stealth, semithick, dashed, red!70!black},
  lab/.style={font=\scriptsize, fill=white, inner sep=1pt, align=center},
  approx/.style={->, >=Stealth, semithick, densely dotted}]
\node[frontier] (bin) at (3,4.7) {binary: {\dualpc} $\eqp$ {\reslp} $\eqp$ {\rescp} (Theorem~\ref{th:equiv})};
\node[frontier] (un) at (3,3.1) {unary: {\dualpc} $\eqp$ {\reslp} $\eqp$ {\rescp} (Theorem~\ref{th:equiv})};
\node[known] (tcp) at (0.4,1.55) {unary treelike:\\ {\rescp}};
\node[known] (tlp) at (-4.6,1.55) {unary treelike:\\ {\reslp}};
\node[known] (res2) at (4.3,1.45) {{\restwo}};
\node[known] (ucp) at (3,-0.4) {unary: {\cp}};
\node[known] (nsr) at (3,-2) {{\dualns} $\eqp$ {\treedualpc} \cite{AGH25}\\ (unary $\eqp$ binary \cite{HS26})};
\draw[sim] (un) -- (bin);
\draw[sim] (ucp) -- node[lab, above right,sloped,pos=0.75]{\cite{Stabbing}} (tcp);
\draw[sim] (tcp.north) -- (tcp.north |- un.south);
\draw[approx] ([yshift=3pt]tcp.west) -- node[lab, above]{size $S^{O(\log S)}$\\ (Proposition~\ref{prop:tree-int})} ([yshift=3pt]tlp.east);
\draw[sim] ([yshift=-3pt]tlp.east) -- ([yshift=-3pt]tcp.west);
\draw[sim] (res2.north) -- node[lab, right, pos=0.45]{\cite{AGH25}} (res2.north |- un.south);
\draw[sim] (nsr) -- node[lab, right,pos=0.5]{\cite[Corollary 4.4]{HS26}} (ucp);
\draw[sep] (ucp) -- node[lab, below, sloped, pos=0.5]{\cite{Sok26}} (res2);
\end{tikzpicture}
\caption{\small Proof systems for CNFs considered in this paper; $\eqp$ denotes polynomial equivalence.
A solid arrow $\Psi\to\Pi$ means that $\Pi$ polynomially simulates $\Psi$;
a dotted arrow means that a $\Psi$-refutation of size $S$ of a CNF in $n$ variables can be transformed into a $\Pi$-refutation of the indicated size;
a dashed arrow $\Psi\dashrightarrow\Pi$ means that there are formulas with polynomial-size $\Pi$-refutations
that require size $2^{N^{\Omega(1)}}$ in $\Psi$.
For {\cp} and {\restwo}, a quasipolynomial separation is due to \cite{ABE02};
the exponential separation was communicated to us by Sokolov \cite{Sok26}.
As everywhere in this paper, the coefficients of the variables in the unary linear systems are integers, while the tropical coefficients are rationals
(Section~\ref{sec:size} explains where this matters).
Superpolynomial lower bounds for CNFs are known for the systems in the green boxes
and are open for the systems in the yellow boxes.}\label{fig:map}
\end{figure}

\smallskip
Fig.~\ref{fig:map} shows the resulting map of proof systems.

\paragraph{The method.}
Both {\reslp} and {\dualpc} can split (that is, introduce axioms that correspond to tautological disjunctions) only on single variables.
In order to reason about a linear form with coefficients written in binary, one needs a case analysis that does not branch on all its partial sums --- there are far too many of them.
We write every coefficient as a sum of powers of two and split on the summands instead, gradually decreasing the power of two. %
At every step, the partial sums that are ``not yet decided'' (whose sign may still be changed by the remaining summands) lie in a short interval and are equal modulo the current power of two; hence there are only a few of them,
and a daglike proof can merge the branches with equal partial sums (see
Fig.~\ref{fig:dp} in Section~\ref{sec:dp}).
This is the same reason why ordered binary decision diagrams of pseudo-Boolean constraints with power-of-two coefficients are small \cite{Abio12},
and it generalizes the induction on partial sums used for unary coefficients \cite{HK06,GHP02}.

In {\reslp}, this case analysis gives the integer splits of {\rescp} directly (Lemma~\ref{lem:reslp-int})
(and the rounding rule of {\rescp} \cite{Kra98} is easily simulated by such splits \cite[Note 2.18]{AGH25}).
In {\dualpc}, splitting on a variable uses the tropical powers of the Boolean axiom $x\oplus\vx=0$ (\cite[Lemma 7.8]{AGH25} proves that they can be derived efficiently).
Since min-plus inequalities cannot express negations, we need a workaround.
Namely, we attach to every node of this case analysis (see Fig.~\ref{fig:dp}) a disjunctive statement with a strict inequality,
which turns into the conclusion of {\SUMtr} at the initial node (Lemma~\ref{lem:sumtr}).

This does not contradict \cite[Theorem 7.5]{AGH25}, mentioned above: that theorem is about exact simulation, without any loss in the constant term.
Our derivation uses transitivity, and when a treelike derivation is converted into an algebraic combination of its premises,
its conclusion is weakened by an arbitrarily small constant (cf.\ \cite[Theorem 4.1]{AGH25}).
This loss does not matter for refutations, but \cite[Theorem 7.5]{AGH25} shows that it cannot be avoided for derivations,
even for the constant-size treelike derivation that Lemma~\ref{lem:sumtr} gives for the instance considered there (see Remark~\ref{rem:agh-static}).

For the unary setting, we also need to control the denominators of rational numbers:
in the translation from tropical proofs to {\reslp}, every comparison of two tropical terms becomes a linear inequality whose constant term is rounded separately
(Section~\ref{sec:trop-to-lin}),
because the common denominator of unrelated tropical coefficients can be exponentially large;
and in the converse translation, nonnegative linear combinations of unary inequalities are computed bit by bit (Lemma~\ref{lem:conic}).

\paragraph{A separation between the daglike and the treelike cases.}
As communicated to us by Sokolov \cite{Sok26}, {\restwo} is exponentially stronger than {\cp}:
there are CNFs in $N$ variables with polynomial-size {\restwo} refutations that require size $2^{N^{\Omega(1)}}$ in Cutting Planes.
As {\restwo} is essentially a subsystem of unary {\reslp}, %
the same holds for unary {\rescp} (answering a question in \cite{HS26}), %
and, by Theorem~\ref{th:equiv}, for unary daglike {\dualpc}.
Since unary {\cp} polynomially simulates {\dualns} and treelike {\dualpc} \cite[Corollary 4.4]{HS26},
daglike {\dualpc} is exponentially stronger than treelike {\dualpc} and {\dualns}, already with numbers written in unary.
The separations of {\restwo} from {\cp} stated earlier use clique-colouring formulas and are only quasipolynomial \cite{ABE02,Stabbing2}; %
for unary {\rescp}, the clique-colouring formulas %
give quasipolynomial upper bounds against exponential lower bounds for {\cp}.

\paragraph{Lower bounds for systems without Boolean axioms.}
For inputs that are not CNFs, the lower bounds of \cite{AGH25} are for static refutations:
for example, the binomial $x^{\odot 2^n}=-1$ requires {\dualns} refutations of size greater than $2^n$,
while it has short daglike {\dualpc} refutations with exponents written in binary \cite[Theorem 7.16 and Lemma 3.6]{AGH25}.
We prove lower bounds for daglike {\mppc} (Section~\ref{sec:nonboolean}).
A tropical version of the telescopic system of Lazard, Mora and Philippon (see \cite{Bro87,GV01}) has short proofs with binary numbers
but requires exponential size if either the coefficients or the exponents are written in unary
(for CNFs, it is open whether binary numbers can give such an advantage);
for unary exponents, this also follows from the degree lower bound of \cite{GrPo18} and the proof of \cite[Theorem 4.1]{AGH25}.
This example shows how a lower-bound argument can exploit the freedom in the values of the variables, which the Boolean axioms take away.

The same freedom gives exponential lower bounds for daglike {\rescp} without the Boolean box axioms, even if the axioms $x\ge0$ are kept:
there are 3-CNFs whose translations require $2^{L^{\Omega(1)}}$ lines in such refutations, regardless of the coefficients and of the number of inequalities in a line,
while with the Boolean box axioms they have polynomial-size refutations in Cutting Planes with coefficients written in unary (Theorem~\ref{th:nobox}).
These 3-CNFs are built from hard formulas by representing every variable and its negation by two separate variables,
tied by gadgets that enforce the usual $\{0,1\}$ encoding of truth values only together with the Boolean box axioms.
Without these axioms, every Boolean variable may have its own ``\emph{truth encoding}'': its truth values may be encoded by $0$ and any power of two in a polynomial range
(other fixed encodings are also used, for example,
$\{\pm1\}$ in algebraic proof systems \cite{Gri98,BGIP01,Sok20} and $\{0,\infty\}$ in tropical proof systems \cite{AGH25}).
The proof chooses the truth encodings after seeing the refutation and then translates the refutation into DNF resolution (Section~\ref{sec:scales}).

As far as we know, these are the first superpolynomial lower bounds for a daglike version of {\rescp} without restrictions on the coefficients and on the number of inequalities in a line.
In both settings, bounding the values of the variables makes the instances easy:
with the Boolean axioms, the telescopic system has short refutations, and so do these CNFs with the axioms $x\le1$.

\begin{remark}[Lov\'asz--Schrijver proofs]\label{rem:lsd}
For a CNF $F$, let $M(F)$ denote the minimal size of a unary daglike {\dualpc} refutation of $F$;
by Theorem~\ref{th:equiv}, it is polynomially related to the minimal size of daglike {\rescp} refutations of $F$ with coefficients written in unary.
For a constant $d\ge2$, let {\LSd} denote the Lov\'asz--Schrijver proof system of degree~$d$ \cite{GHP02}, so that $\LS=\fancy{LS$^2$}$;
we say that its coefficients are \emph{unary rationals} if the numerator and the denominator of every coefficient are written in unary.
One could check that strong lower bounds for unary {\dualpc} transfer to {\LSd}:
if $F_n$ are unsatisfiable CNFs in $n$ variables of size $n^{O(1)}$ such that $M(F_n)\ge2^{\Omega(n)}$, then for every constant $d\ge2$,
every {\LSd} refutation of $F_n$ with unary rational coefficients has size $2^{\Omega(n)}$,
and the minimal size of {\LSd} refutations of $F_n$ with binary rational coefficients is $n^{\omega(1)}$.
\delayproofs{Corollary~\ref{cor:ls-transfer}}
\end{remark}

\subsection{Organization of the paper}
Section~\ref{sec:definitions} recalls the definitions and basic tools.
Section~\ref{sec:dp} contains the case analysis on sums with binary coefficients and its applications in {\reslp} and {\dualpc}.
Section~\ref{sec:equiv} proves the equivalence theorem and discusses the role of the numbers.
Section~\ref{sec:nonboolean} contains the lower bounds for systems without Boolean axioms,
and Section~\ref{sec:open} recalls the frontier question.

\section{Definitions}\label{sec:definitions}

\subsection{Proofs, simulations, and the size of numbers}\label{sec:size}
We use $\poly(n)$ to denote any polynomially bounded function, that is, $\poly(n)$ abbreviates $n^{O(1)}$.

All proofs are \emph{daglike} unless stated otherwise:
a proof is a sequence of lines,
each of which is an axiom or follows from earlier lines by an inference rule,
and a derived line can be used as a premise any number of times.
In a \emph{treelike} proof, every use of a line as a premise requires its own derivation.
A \emph{static} proof (such as an {\mpns} proof below) consists of a single algebraic combination of axioms.

A proof system $\Pi$ \emph{polynomially simulates} a proof system $\Psi$ for the same language if
every $\Psi$-proof of size $s$ of an input $F$ can be transformed into a $\Pi$-proof of $F$
of size $\poly(s+|F|)$ (cf.\ \cite{CR79}). All polynomial simulations in this paper
are in fact \emph{$p$-simulations}, that is, they can be computed in time $\poly(s+|F|)$.
The systems are \emph{polynomially equivalent} if each of them polynomially simulates the other.

The \emph{size} of a proof is the total number of symbols needed to write down its lines
(and the references to the premises of each inference).
Indices of variables are written in binary.
A rational number is written as the pair of its numerator and positive denominator,
and its size is the sum of their sizes.
Numbers are written either in \emph{binary} or in \emph{unary}.
In the proof systems with affine forms (Section~\ref{sec:linear}), the numbers in question are the coefficients of the variables
and the constant terms; in the tropical proof systems (Section~\ref{sec:tropical}), these are the \emph{tropical coefficients}
(the constants $c$ in the terms $c\odot m$) and the \emph{tropical exponents} (the degrees of the variables in the monomials $m$).
The natural translation between the two worlds (Section~\ref{sec:translations})
maps the coefficients of the variables to tropical exponents and the constant term to the tropical coefficient,
see Fig.~\ref{fig:dictionary}.
\begin{figure}[ht]
\centering
\begin{tabular}{ccc}
affine function on $\{0,1\}^n$ & & tropical term in the dual variables\\ \hline
$c+\sum_i a_ix_i$ \quad ($a_i\ge 0$) & $\longleftrightarrow$ & $c\odot\bigodot_i x_i^{\odot a_i}$\\
$c+\sum_i a_i(1-x_i)$ \quad ($a_i\ge 0$) & $\longleftrightarrow$ & $c\odot\bigodot_i \vx_i^{\odot a_i}$\\
coefficients of the variables & $\longleftrightarrow$ & tropical exponents (degrees)\\
constant term & $\longleftrightarrow$ & tropical coefficient\\
nonnegative linear combination & $\longleftrightarrow$ & tropical product (powers and products)\\
disjunction of inequalities & $\longleftrightarrow$ & tropical sum ($\min$)
\end{tabular}
\caption{The dictionary between affine functions and tropical terms over the dual variables $x_i$, $\vx_i$ (Section~\ref{sec:translations}).}\label{fig:dictionary}
\end{figure}

Accordingly, in the \emph{unary} versions of the proof systems with affine forms
the coefficients of the variables are integers written in unary (following \cite{HK06}),
and a tropical proof is called \emph{unary} if both its coefficients and its exponents are written in unary,
and \emph{binary} if both are written in binary.
In the two \emph{mixed} encodings one kind of numbers is written in unary and the other one in binary.
As in \cite{AGH25}, if the encoding is not mentioned, numbers are written in binary.
In the unary setting of \cite[Theorem 4.1]{AGH25}, all tropical coefficients of a proof have one common denominator,
whereas we write the numerator and the denominator of every number separately.
This makes no difference for daglike {\dualpc}, whose coefficients can be made integral (Proposition~\ref{prop:integral}),
nor for {\dualns} and treelike {\dualpc} on CNFs, whose binary refutations can be converted into unary ones with a common denominator
\cite[Corollary 3.7]{HS26}, \cite[Theorem 4.1]{AGH25}.

\emph{Integers and rationals.}
The tropical coefficients are rationals, as in \cite{AGH25},
and the coefficients of the variables in the unary linear systems are integers, as in \cite{HK06};
the latter correspond to the tropical exponents, which are integers by definition.
Rational coefficients of the variables written in unary can make a single inequality exponentially shorter than any equivalent disjunction of inequalities with integer coefficients (Proposition~\ref{prop:rational}),
and clearing the denominators of a line produces integers of polynomial bit size.
Apart from rational coefficients of the variables written in unary, rationals in daglike proofs can be replaced by integers at a polynomial cost:
in the binary setting, by clearing the denominators (see \cite[Propositions 3.1 and 7.9]{AGH25}),
and in the unary setting, by Proposition~\ref{prop:integral} for the tropical coefficients and by Theorem~\ref{th:equiv} for the constant terms of {\ureslp} and {\urescp}.
In contrast, the static system {\dualns} needs rational coefficients: with integer coefficients, it refutes no CNF without the empty clause (see after Proposition~\ref{prop:integral}).

\subsection{Tropical arithmetic and tropical proof systems}\label{sec:tropical}
We recall briefly the definitions of \cite{AGH25}.

\paragraph{Tropical polynomials.}
The tropical semifield $\QQi=\QQ\cup\{+\infty\}$ has the operations $a\oplus b=\min\{a,b\}$
and $a\odot b=a+b$, where $a\oplus\infty=a$ and $a\odot\infty=\infty$.
For variables $\vec x=(x_1,\ldots,x_n)$ and $I=(i_1,\ldots,i_n)\in\NN_0^n$, a \emph{monomial}
$\vec x^I=x_1^{\odot i_1}\odot\cdots\odot x_n^{\odot i_n}$ has \emph{degree} $i_1+\cdots+i_n$,
and its value at a point is $i_1x_1+\cdots+i_nx_n$ (with $0\cdot\infty=0$).
A \emph{term} is a product $c\odot\vec x^I$ of a monomial and a \emph{coefficient} $c\in\QQ$, or the constant term $\infty$
(a non-constant term always has a finite coefficient).
A \emph{tropical polynomial} is a tropical sum of terms with pairwise distinct monomials
(when two terms have the same monomial, we keep the one with the smaller coefficient);
the empty sum is the polynomial $\infty$.
A \emph{(min-plus) inequality} $p\le q$ is a pair of tropical polynomials, and
an equation $p=q$ abbreviates the two inequalities $p\le q$ and $q\le p$.

\medskip\noindent
\begin{center}\emph{Unless stated otherwise, in tropical systems the coefficients are \underline{rationals} (written as numerators and denominators) and the exponents are \underline{nonnegative integers}, all written \underline{in binary}.}\end{center}

\medskip\noindent
An inequality $p\le q$ is \emph{contradictory} if
$q$ contains a finite constant term and
for every monomial occurring in $p$ (including the constant one), $q$ contains the same monomial with a strictly smaller coefficient
\cite[Definition 2.10]{AGH25}. A contradictory inequality has no roots.

\paragraph{The systems {\mpns} and {\mppc}.}
Let $S$ be a set of min-plus inequalities.
An {\mpns} (Min-Plus Nullstellensatz) refutation of $S$
is a contradictory inequality of the form
$\bigoplus_j t_j\odot p_j\le\bigoplus_j t_j\odot q_j$,
where each $p_j\le q_j$ belongs to $S$ or is one of the trivial axioms $0\le0$ and $p\le\infty$,
and each $t_j$ is a term \cite[Theorem 2.5 and Definition 2.6]{AGH25}.
An {\mppc} (Min-Plus Polynomial Calculus) refutation of $S$ \cite[Definition 2.10]{AGH25}
is a sequence of inequalities ending with a contradictory inequality,
where each inequality is an axiom
\[
\axiom{f\le g}\ \mbox{for $(f\le g)\in S$},\qquad
\axiom{0\le 0},\qquad
\axiom{p\le \infty}\ \mbox{for a tropical polynomial $p$}\ \WEAK,
\]
or follows from earlier inequalities by one of the rules
\[
\lrule{p\le q\qquad p'\le q'}{p \oplus p' \le q \oplus q'}\ \mbox{(minimum)},\qquad
\lrule{p\le q}{t\odot p\le t\odot q}\ \mbox{(multiplication by a term $t$)},
\]
\[
\lrule{p\le h \qquad h\le r}{p\le r}\ \mbox{(transitivity)}.
\]
We will freely use the following simple consequences of the rules \cite[Notes 2.7 and 2.12--2.14]{AGH25}:
\emph{weakening} (dropping a term from the right-hand side or adding a term to the left-hand side),
\emph{substitution} of an inequality into a side of another inequality,
the \emph{tropical product} of two inequalities, and the inequalities $0\le c$ for constants $c\ge0$.
Multiplication by the constant term $\infty$ produces an instance of {\WEAK}, so it can be ignored.

\paragraph{Boolean variables: {\dualns} and {\dualpc}.}
For every propositional variable $x$ we use two tropical variables, $x$ and its \emph{dual} $\vx$, and the axioms
\[
x\odot\vx=1\quad(01/\!\odot),\qquad\qquad x\oplus\vx=0\quad(01/\!\oplus),
\]
whose common roots are exactly $(x,\vx)\in\{(0,1),(1,0)\}$; the value $1$ of $x$ means $\true$.
We denote literals by $l,l_1,l_2,\ldots$; in the tropical setting a literal is a variable $x$ or its dual $\vx$,
and $\vl$ denotes the dual of the literal $l$.
A clause $l_1\lor\cdots\lor l_k$ is encoded by either of the inequalities
\[
1\le l_1\odot l_2\odot\cdots\odot l_k\quad\mbox{(I)},\qquad\qquad
\vl_1\oplus\vl_2\oplus\cdots\oplus\vl_k\le0\quad\mbox{(D)};
\]
the two encodings have polynomial-size unary treelike derivations from each other \cite[Lemma 3.5]{AGH25}.
The systems {\mpns} and {\mppc} applied to these encodings of CNFs augmented with $(01/\!\odot)$ and $(01/\!\oplus)$
are the propositional proof systems {\dualns} and {\dualpc} \cite{AGH25}.
Note that the values of all monomials in these systems are bounded, so the requirement on the constant term in the
definition of a contradictory inequality can always be satisfied, and in fact, the last line
of an {\dualpc} refutation can be assumed to be $1\le0$ \cite[Theorem 3.8]{AGH25}.

\paragraph{Tropical resolution.}
The paper \cite{AGH25} also considered the rule %
\[
\lrule{t \oplus f \le 0\qquad t' \oplus f \le 0}{(t \odot t') \oplus f \le 0}
\ \ \mbox{for terms $t,t'$ and a tropical polynomial $f$}.
\tag{\tSUMtr}
\]
It is the tropical counterpart of the rule {\SUMlp} of {\reslp} below:
if we read $t\le0$ and $t'\le0$ as linear inequalities and $f\le0$ as a disjunctive context,
the rule adds two inequalities in a common context.
The system {\dualpc} augmented with this rule is denoted {\dualpcres}.

\subsection{Proof systems working with linear inequalities}\label{sec:linear}
The lines of the following systems are (disjunctions of) inequalities $f\ge0$,
where $f$ is an affine function of the variables $x_1,\ldots,x_n$.
A clause $l_1\lor\cdots\lor l_k$ is encoded by $l_1+\cdots+l_k\ge1$, where a negative literal $\neg x$ is
written as $1-x$, and the \emph{Boolean box axioms} $x\ge0$ and $1-x\ge0$ are available for every variable (see, e.g., \cite{CCT87,GHP02,HK06,AGH25}).

\medskip\noindent
\centerline{{\emph{Unless stated otherwise, in these systems the coefficients are \underline{rational} numbers written \underline{in binary}.}}}

\medskip\noindent
A refutation derives $-1\ge0$.

\paragraph{Static and dynamic systems without disjunctions.}
The (incomplete) system LP uses the rule
\[
\lrule{f_1\ge 0\quad\cdots\quad f_k\ge0}{\sum_{i=1}^k\lambda_if_i\ge0}\qquad(\lambda_i\in\QQ_{\ge0}),
\]
as in \cite{HK06}; Cook, Coullard and Tur\'an \cite{CCT87} use combinations of any number of earlier lines in Cutting Planes,
and many later papers use $k=2$ (the larger arity is simulated with a polynomial overhead in the binary setting,
and we discuss the unary setting in Section~\ref{sec:lin-to-trop}).
The multipliers $\lambda_i$ can be either written down or recovered by linear programming from the premises and the conclusion;
our simulations work in both conventions.
The \emph{Cutting Planes} system {\cp} \cite{Gom58,Chv73,CCT87} augments LP with the \emph{rounding} (Gomory--Chv\'atal cut)
\[
\lrule{f-\lambda\ge0}{f-\lceil\lambda\rceil\ge0}\qquad(\mbox{the coefficients of $f$ are integers, $\lambda\in\QQ$});
\]
together with the LP rule, it allows one to derive $L\ge\lceil b/q\rceil$ from $qL\ge b$ for a linear form $L$ with integer coefficients
and an integer $q>0$.
The \emph{Lift-and-Project} system {\lnp} \cite{BCC93,HK06} augments LP with the rule
\[
\lrule{f\ge0\qquad g\ge0}{(xf+(1-x)g)\bmod(x^2-x)\ge0}\qquad\mbox{for a variable $x$, provided the result is affine.}
\]
The \emph{Lov\'asz--Schrijver} system {\LS} \cite{LS91,Lov94,Pud99,GHP02} (see also \cite[Section 6.5]{Kra19}) works with inequalities of degree at most two:
it has the axioms $x^2-x\ge0$ and $x-x^2\ge0$ in addition to the Boolean box axioms and the clauses, and the rules
\[
\lrule{f\ge0}{xf\ge0},\qquad\lrule{f\ge0}{(1-x)f\ge0}\qquad\mbox{for an affine $f$ and a variable $x$},
\]
in addition to the LP rule (now applied to inequalities of degree at most two).
The unary versions {\ucp}, {\ulnp}, {\uLS} have integer coefficients written in unary
(in {\ucp}, the constant term of the premise of a rounding may be rational \cite[footnote~3]{HK06}).

\paragraph{\fancy{Res(\ldots)}-type systems.}
Kraj\'{\i}\v{c}ek \cite{Kra98} introduced the system {\rescp} (also called \fancy{R(CP)}),
which extends {\cp} to disjunctions of inequalities (see also \cite[Section 7.1.1]{Kra19}, where our integer-split axioms are the negation rules);
\cite{HK06} defined the general construction \fancy{R($S$)} for a system $S$, in particular {\reslp} (also called \fancy{R(LP)}).
The lines of {\reslp} are disjunctions of linear inequalities, viewed as sets;
so the context $\Gamma$ in the rules below may also contain an active disjunct, which then remains in the conclusion.
We call these inequalities the \emph{atoms} of the line.
Its axioms are the input inequalities, the Boolean box axioms and
\[
\axiom{(x-1 \ge 0) \;\lor\; (-x\ge 0)}\ \mbox{for every variable $x$},\tag{\tBOOL}
\]
and its rules are weakening (adding a disjunct), the removal of a false constant disjunct, such as $-1\ge0$,
and the LP rule applied inside a common disjunctive context $\Gamma$:
\[
\lrule{(f_1 \ge 0) \vee \Gamma\quad\cdots\quad (f_k \ge 0) \vee \Gamma}{
(\lambda_1 f_1 + \cdots+\lambda_k f_k \ge 0) \vee \Gamma}\qquad(\lambda_i\in\QQ_{\ge0}). \tag{\tSUMlp}
\]
With the Boolean box axioms, the removal rule is redundant,
since an LP step with these axioms turns a false constant disjunct into any other disjunct of the same line \cite{HK06};
we need this rule in Section~\ref{sec:rescp-nobox}, where these axioms are dropped.

The system {\rescp} augments {\reslp} with the axioms
\[
\axiom{(f-1\ge0)\lor(-f\ge0)}\ \mbox{for an affine $f$ with integer coefficients} \tag{\tINT}
\]
and the rounding rule applied inside a disjunctive context \RO; the latter can be simulated using {\INT}
\cite[Note 2.18]{AGH25}.

In the unary versions {\ureslp} and {\urescp} (denoted \fancy{R(LP$^1$)}, \fancy{R(CP$^1$)} in \cite{HK06}),
the coefficients of the variables and the constant terms are integers written in unary,
except that in {\urescp} the constant term of the premise of a rounding may be rational \cite[footnote~3]{HK06};
by Theorem~\ref{th:equiv}, allowing rational constant terms written in unary in all lines gives polynomially equivalent daglike systems.
In the binary setting, {\reslp} with integer coefficients polynomially simulates {\reslp} with rational coefficients
\cite[Proposition 3.1]{AGH25}.
\emph{Treelike} {\rescp} is polynomially equivalent to the \emph{Stabbing Planes} system of Beame et al.\ \cite[Theorems 9 and 10]{Stabbing}.

\paragraph{DNF resolution.}
The lines of {\resinfty} are DNFs (disjunctions of conjunctions of literals),
and {\resk} is its restriction to $k$-DNFs \cite{Kra01} (see also \cite[Section 5.7]{Kra19}).
We use the following rules (cf.\ \cite[Definition 2.19]{AGH25} and \cite{Kra01}):
\[
        \axiom{(l_1 \wedge \cdots \wedge l_m) \vee \neg l_1 \vee \cdots \vee \neg l_m},\qquad
        \lrule{A \vee (l_1 \wedge \cdots \wedge l_m) \quad A \vee \neg l_1 \vee \cdots \vee \neg l_m}{A},\qquad
        \lrule{A}{A \vee B},
\]
where $A$ and $B$ are DNFs, in addition to the conjunction introduction
$\lrule{A\lor U\quad A\lor V}{A\lor(U\land V)}$ for conjunctions $U$ and $V$.
As for {\reslp}, a DNF is viewed as a set of conjunctions and a conjunction as a set of literals, so that $U\land V$ is the conjunction of the literals of $U\cup V$.
The system {\resinfty} is essentially a subsystem of {\ureslp}: a conjunction $l_1\land\cdots\land l_m$ is represented by
the inequality $l_1+\cdots+l_m\ge m$ (see \cite[after Definition 2.19]{AGH25}).

\subsection{Translations and basic tropical derivations}\label{sec:translations}
\paragraph{Translations.}
In the following, the tropical variables are the dual variables $x_i,\vx_i$ of the {\dualpc} setting.
For an affine function $f=c+\sum_i a_ix_i$ with integer coefficients $a_i$ and a rational constant term $c$,
its \emph{tropical translation} \cite[Section 5.1]{AGH25} is the term
\[
\trns{f}=c'\odot\bigodot_{i:\,a_i>0}x_i^{\odot a_i}\odot\bigodot_{i:\,a_i<0}\vx_i^{\odot(-a_i)},
\qquad c'=c+\sum_{i:\,a_i<0}a_i,
\]
that is, we replace every summand $a_ix_i$ with $a_i<0$ by $(-a_i)(1-x_i)+a_i$ and read the result tropically.
Conversely \cite[Section 5.2]{AGH25}, for a finite term $u$ the affine function $\rtrns{u}$
is obtained by reading $u$ as an affine function and replacing every $\vx_i$ by $1-x_i$.
Then $\rtrns{\trns{f}}=f$, and $\rtrns{u}$ coincides with the value of $u$ at every root of the axioms $(01/\!\odot)$, $(01/\!\oplus)$
(identifying $x\in\{0,1\}^n$ with the root $(x,1-x)$).
Two finite terms $u,u'$ with $\rtrns{u}=\rtrns{u'}$ differ only by factors $x_i\odot\vx_i$ compensated by the coefficient;
replacing $(x_i\odot\vx_i)^{\odot a}$ by the constant $a$ (using the $a$-th power of $(01/\!\odot)$) we can transform one of them into the other
inside any inequality \cite[Proposition 5.1]{AGH25}.
Since two inequalities between terms can be added (multiply them by the appropriate sides of each other and use transitivity),
the $a$-th power can be derived by repeated doubling in $O(\log(2+a))$ steps;
in particular, $\trns{f+g}$ can be transformed into $\trns{f}\odot\trns{g}$ and back in polynomial size in either encoding.

\paragraph{Comparing terms.}
The following lemma is our main tool for deriving ``semantically obvious'' inequalities.
\begin{lemma}[comparison of terms]\label{lem:compare}
Let $u$ and $v$ be terms (in the dual variables) such that $\rtrns{u}\le\rtrns{v}$ everywhere on $\{0,1\}^n$
(where $\rtrns{\infty}=\infty$).
Then {\dualpc} derives $u\le v$ from $(01/\!\odot)$ and $(01/\!\oplus)$ in size polynomial in the sizes of $u$ and $v$,
both when numbers are written in unary and when they are written in binary.
Every tropical coefficient in this derivation has the form $z$, $c_u+z$, $c_v+z$ or $c_v-c_u+z$, where $c_u,c_v$ are the coefficients of $u,v$
and $z$ is an integer whose absolute value is at most twice the sum of the exponents in $u$ and $v$.

Consequently, if every term $v$ of a tropical polynomial $q$ satisfies $\rtrns{u}\le\rtrns{v}$ on $\{0,1\}^n$ for some term $u$
of a tropical polynomial $p$, then $p\le q$ has a derivation of size polynomial in the sizes of $p$ and $q$.
\end{lemma}
\begin{proof}
If $v=\infty$, use {\WEAK}. If $u=\infty$, then $v=\infty$.
Otherwise write $\rtrns{v}-\rtrns{u}=\delta+\sum_i a_il_i$, where $a_i>0$ are integers and $l_i$ are literals
on pairwise distinct variables (read as $x$ or $1-x$);
then $\delta=\min_{\{0,1\}^n}(\rtrns{v}-\rtrns{u})\ge0$.
From $0\le x\oplus\vx$ derive $0\le x$ and $0\le \vx$ by weakening;
take the powers $0\le l_i^{\odot a_i}$ by repeated doubling, add them, and add $0\le\delta$ (by multiplying the sides of
inequalities as above).
Multiplying the result by $u$ gives $u\le u\odot\delta\odot\bigodot_il_i^{\odot a_i}$,
and the right-hand side is transformed into $v$ by cancelling or introducing pairs $x_i\odot\vx_i$ as explained above.

For the second claim, for every term $v$ of $q$ derive $p\le u\le v$, where $p\le u$ is weakening,
and take the minimum of these inequalities over all terms $v$ of $q$ (if $q=\infty$, use {\WEAK}).
\end{proof}

\paragraph{Case analysis on a literal.}
The tropical way of ``splitting'' on the value of a literal is to use
the powers of the Boolean axiom $(01/\!\oplus)$:
\begin{equation}\label{eq:powered}
l^{\odot K}\oplus \vl^{\odot K}\le0 .
\end{equation}
For an integer $K\ge1$, this inequality has an {\dualpc} derivation from $(01/\!\oplus)$ of size polynomial in the binary length of $K$
\cite[Lemma 7.8]{AGH25}.
\begin{lemma}[case analysis]\label{lem:cases}
Let $p,p_0,p_1$ be tropical polynomials, $l$ a literal and $K\ge1$ an integer.
From $p_0\le0$, $p_1\le0$, $p\le l^{\odot K}\odot p_0$ and $p\le \vl^{\odot K}\odot p_1$,
one can derive $p\le0$ in a constant number of steps using~\eqref{eq:powered}.
\end{lemma}
\begin{proof}
Multiply $p_0\le0$ by $l^{\odot K}$ and $p_1\le 0$ by $\vl^{\odot K}$, and use transitivity to get
$p\le l^{\odot K}$ and $p\le \vl^{\odot K}$. Their minimum is $p\le l^{\odot K}\oplus \vl^{\odot K}$; apply~\eqref{eq:powered}.
\end{proof}
Informally, multiplying by $l^{\odot K}$ (adding $Kl$) does nothing when $l=0$ and adds a large penalty when $l=1$;
thus $p\le l^{\odot K}\odot p_0$ says ``$p\le p_0$ when $l$ is false''.

\paragraph{Growing a positive constant.}
The following trick of \cite[Theorem 3.8]{AGH25} removes a false constant disjunct from a line $p\oplus\beta\le0$.
\begin{lemma}[doubling a constant]\label{lem:double}
Let $p$ be a tropical polynomial and $\beta>0$ a constant. Then $p\oplus 2\beta\le0$ can be derived from $p\oplus\beta\le0$
in $O(|p|)$ steps of {\mppc} (using only the inequality $0\le\beta$).
Consequently, if also $p\le B$ is derivable for a constant $B>0$, then $p\le 0$ is derivable using $O(\log(2+B/\beta))$ additional
doublings.
\end{lemma}
\begin{proof}
Let $J=p\oplus2\beta$. By weakening, $J\le p$.
Multiplying the premise by $\beta$ gives $(\beta\odot p)\oplus2\beta\le\beta$,
and $J\le(\beta\odot p)\oplus2\beta$ follows from $0\le\beta$ term by term; hence $J\le\beta$.
The minimum of $J\le p$ and $J\le\beta$ is $J\le p\oplus\beta\le0$.
For the second claim, double $\beta$ until it exceeds $B$; then $p\le p\oplus B\le p\oplus 2^r\beta\le0$.
\end{proof}

\section{Case analysis on sums with binary coefficients}\label{sec:dp}
Both {\reslp} and {\dualpc} can reason by cases only about the values of single variables:
{\reslp} uses the axiom {\BOOL}, and {\dualpc} uses the Boolean axiom $(01/\!\oplus)$ (in the form of Lemma~\ref{lem:cases}).
To derive a statement about an affine function $h=c+\sum_ia_ix_i$, such as the integer split
$(h-1\ge0)\lor(-h\ge0)$ of {\rescp}, one has to split on the variables of $h$ one by one.
A treelike case analysis creates exponentially many branches.
A daglike proof can merge the branches with equal partial sums $c+\sum_{i\le k}a_ix_i$:
this is how \cite[Lemma 1]{HK06} derived the integer splits in {\ureslp}
(\cite{GHP02} used a similar induction on partial sums in semialgebraic proof systems).
When the coefficients are written in unary, the partial sums take polynomially many values.
With binary coefficients, however, there can be exponentially many partial sums.

The observation behind our main construction is that most partial sums need no further case analysis.
Write every coefficient as a sum of powers of two and split on the summands in the decreasing order of their weights.
When all summands of weight greater than $2^b$ have been processed,
the remaining part of $h$ is a sum of at most $m$ summands of weight at most $2^b$; it is therefore at most $m\cdot 2^b$.
Hence a partial sum that is positive or at most $-m\cdot2^b$ already determines the sign of $h$.
The undecided partial sums lie in an interval of length $m\cdot2^b$ and they are congruent modulo $2^b$
(all processed weights are divisible by $2^b$), so there are at most $m$ of them.
The same phenomenon makes the reduced ordered binary decision diagrams of pseudo-Boolean constraints
with power-of-two coefficients polynomially small \cite[Section 4.1, Corollary 15]{Abio12}
(where the weights are processed in the opposite order);
Ab\'{\i}o et al.\ also decompose general coefficients into powers of two, with repeated occurrences of a variable \cite[Section 4.2, Example 16]{Abio12}.
Note that a variable may occur in several summands (one per nonzero bit of its coefficient), and we split on it several times.
This does not create inconsistencies: the line attached to a state of our case analysis is derived from the axioms alone and
holds for all Boolean assignments, regardless of the path that led to this state.

\subsection{The state diagram of an affine function}\label{sec:states}
\begin{definition}[state diagram]\label{def:states}
Let $h=c+\sum_{i=1}^n a_ix_i$, where $a_i\in\ZZ$ and $c\in\QQ$.
Let $l_i$ be $x_i$ if $a_i>0$ and $1-x_i$ if $a_i<0$, so that $h=c'+\sum_i|a_i|\,l_i$ for $c'=c+\sum_{i:\,a_i<0}a_i$.
In the \emph{binary} setting, expand every $|a_i|$ as a sum of distinct powers of two,
and list the resulting summands as $w_1l_{(1)},\ldots,w_ml_{(m)}$, where every $w_j$ is a power of two,
every $l_{(j)}$ is one of the literals $l_i$, and $w_1\ge w_2\ge\cdots\ge w_m$.
In the \emph{unary} setting, list $|a_i|$ copies of $1\cdot l_i$ for every $i$ (thus all $w_j=1$).
In both cases
\[
h=c'+\sum_{j=1}^m w_jl_{(j)},
\]
and $m$ does not exceed the size of $h$ in the respective setting. Put $R_k=\sum_{j>k}w_j$.

A \emph{state} is a pair $(k,s)$, where $0\le k\le m$ is its \emph{level} and $s\in\QQ$ is its \emph{partial sum};
its \emph{remainder} is the affine function
\[
r_{k,s}=s+\sum_{j>k}w_jl_{(j)}.
\]
The \emph{initial} state is $(0,c')$; its remainder is $h$.
A state is \emph{negative} if $s+R_k\le0$ (then $r_{k,s}\le0$ everywhere on $[0,1]^n$),
\emph{positive} if $s>0$ (then $r_{k,s}\ge s>0$ on $[0,1]^n$), and \emph{undecided} otherwise.
An undecided state $(k,s)$ has level $k<m$ and two \emph{successors} $(k+1,s)$ and $(k+1,s+w_{k+1})$,
corresponding to the values $0$ and $1$ of the literal $l_{(k+1)}$; their remainders satisfy
\begin{equation}\label{eq:successors}
r_{k,s}=r_{k+1,s}+w_{k+1}\,l_{(k+1)}=r_{k+1,s+w_{k+1}}-w_{k+1}\,(1-l_{(k+1)}).
\end{equation}
The \emph{state diagram} $D(h)$ is the set of states reachable from the initial state by taking successors.
\end{definition}

\begin{lemma}[few undecided states]\label{lem:states}
The state diagram $D(h)$ contains at most $(m+1)^2$ states.
Every state $(k,s)\in D(h)$ has $|s|\le|c|+\sum_i|a_i|$, and $s-c'$ is an integer.
\end{lemma}
\begin{proof}
A state $(k,s)$ of level $k<m$ in $D(h)$ has $s=c'+\sum_{j\le k}\varepsilon_jw_j$ for some $\varepsilon_j\in\{0,1\}$.
In the binary setting all $w_j$ with $j\le k$ are divisible by the power of two $w_{k+1}$, and in the unary setting $w_{k+1}=1$;
in both cases $s\in c'+w_{k+1}\ZZ$.
If the state is undecided, then $-R_k<s\le0$, where $R_k\le(m-k)w_{k+1}$ because $w_{k+1}\ge w_{k+2}\ge\cdots$.
A half-open interval of length $(m-k)w_{k+1}$ contains at most $m-k$ points of $c'+w_{k+1}\ZZ$; hence level $k$ has at most $m-k$ undecided states
(and level $m$ has none, because $R_m=0$).
To count all states, including positive and negative terminal states, observe that every state of level $k\ge1$ is a successor of an undecided state of level $k-1$.
There are at most $m-k+1$ such predecessors, each with two successors, so level $k$ has at most $2(m-k+1)$ states in total.
In total, there are at most $1+\sum_{k=1}^m2(m-k+1)=1+m(m+1)\le(m+1)^2$ states.
The bound on $|s|$ is obvious, since $\sum_jw_j=\sum_i|a_i|$.
\end{proof}

\begin{example}\label{ex:dp}
Let $h=4x_1+2x_2+2x_3+x_4-4$; here $c'=-4$, $m=4$, the weights are $4,2,2,1$, and $R_0,\ldots,R_4=9,5,3,1,0$.
The state diagram is shown in Fig.~\ref{fig:dp}.
For example, the state $(2,-4)$ (that is, $x_1=x_2=0$) is negative, because the remaining summands $2x_3+x_4$ cannot exceed $3<4$;
the state $(2,2)$ (that is, $x_1=x_2=1$) is positive.
The state $(3,0)$ is reached from two states, $(2,-2)$ and $(2,0)$;
in our proofs, its line is derived once and used twice.
\end{example}
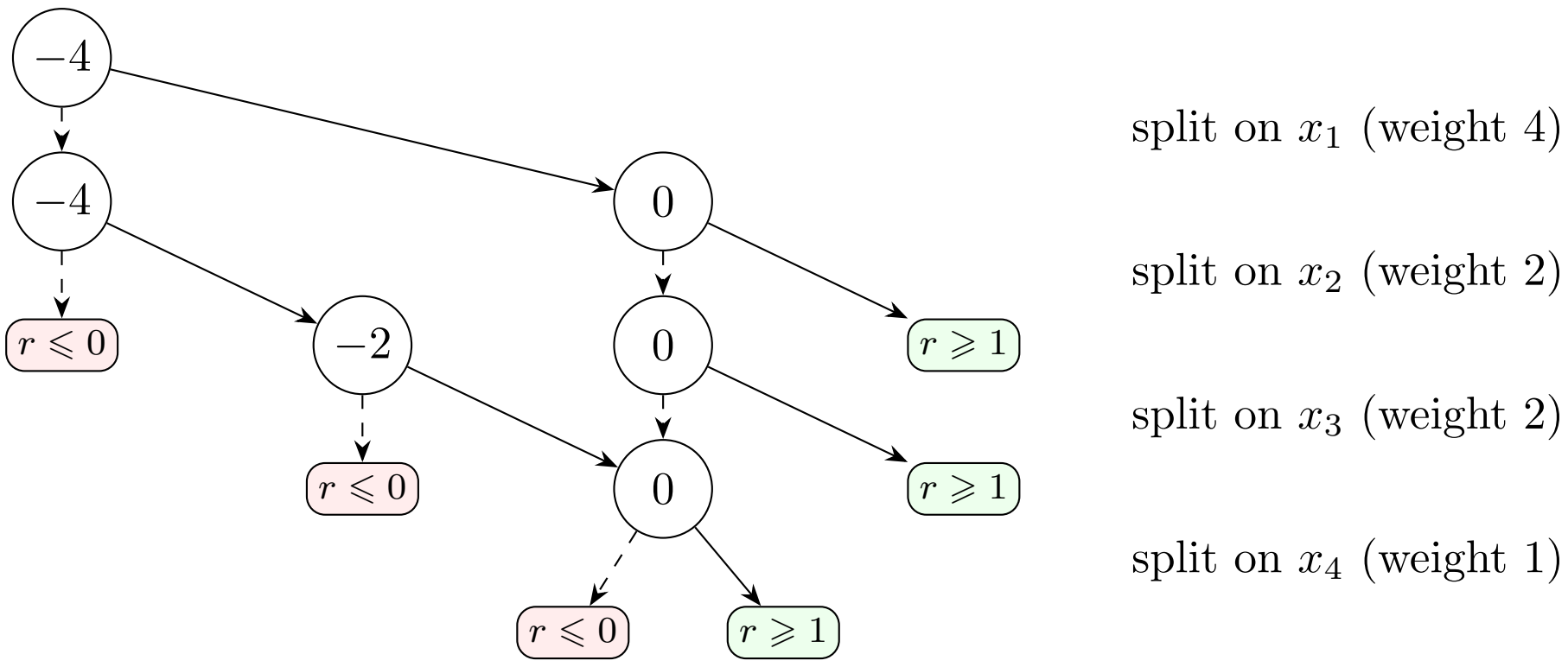
\begin{figure}[ht]
\centering
\begin{tikzpicture}[xscale=1.15,yscale=1.1,
  st/.style={draw,circle,minimum size=7.5mm,inner sep=1pt,font=\small},
  negst/.style={draw,rectangle,rounded corners,fill=red!7,font=\scriptsize,inner sep=2.5pt},
  posst/.style={draw,rectangle,rounded corners,fill=green!7,font=\scriptsize,inner sep=2.5pt},
  ez/.style={->,>=Stealth,dashed},
  eo/.style={->,>=Stealth}]
\node[st] (a) at (-4,0) {$-4$};
\node[st] (b1) at (-4,-1) {$-4$};
\node[st] (b2) at (0,-1) {$0$};
\node[negst] (c1) at (-4,-2) {$r\le0$};
\node[st] (c2) at (-2,-2) {$-2$};
\node[st] (c3) at (0,-2) {$0$};
\node[posst] (c4) at (2,-2) {$r\ge1$};
\node[negst] (d1) at (-2,-3) {$r\le0$};
\node[st] (d2) at (0,-3) {$0$};
\node[posst] (d3) at (2,-3) {$r\ge1$};
\node[negst] (e1) at (-0.6,-4) {$r\le0$};
\node[posst] (e2) at (0.8,-4) {$r\ge1$};
\draw[ez] (a) -- (b1); \draw[eo] (a) -- (b2);
\draw[ez] (b1) -- (c1); \draw[eo] (b1) -- (c2);
\draw[ez] (b2) -- (c3); \draw[eo] (b2) -- (c4);
\draw[ez] (c2) -- (d1); \draw[eo] (c2) -- (d2);
\draw[ez] (c3) -- (d2); \draw[eo] (c3) -- (d3);
\draw[ez] (d2) -- (e1); \draw[eo] (d2) -- (e2);
\node[font=\small,anchor=west] at (3,-0.5) {split on $x_1$ (weight $4$)};
\node[font=\small,anchor=west] at (3,-1.5) {split on $x_2$ (weight $2$)};
\node[font=\small,anchor=west] at (3,-2.5) {split on $x_3$ (weight $2$)};
\node[font=\small,anchor=west] at (3,-3.5) {split on $x_4$ (weight $1$)};
\end{tikzpicture}
\caption{The state diagram $D(h)$ for $h=4x_1+2x_2+2x_3+x_4-4$ (Example~\ref{ex:dp}).
Undecided states are shown by their partial sums $s$; dashed arrows set the next literal to $0$, solid arrows set it to $1$.
Negative and positive states are shown as boxes. The state $(3,0)$ is shared by two branches.}\label{fig:dp}
\end{figure}

\subsection{Integer splits in {\reslp}: binary {\reslp} is equivalent to binary {\rescp}}\label{sec:reslp-int}
We first show the construction in its simplest form, in {\reslp}.

\begin{lemma}[integer splits in {\reslp}]\label{lem:reslp-int}
Let $h$ be an affine function with integer coefficients (including the constant term).
Then {\reslp} derives
\[
(h-1\ge0)\lor(-h\ge0)
\]
from the Boolean box axioms and {\BOOL} in $O((m+1)^2)$ steps, where $m$ is as in Definition~\ref{def:states};
the absolute values of all coefficients in this derivation are at most $|c|+\sum_i|a_i|+1$.
In particular, the derivation has polynomial size both in the unary and in the binary setting.
\end{lemma}
\begin{proof}
For every state $(k,s)\in D(h)$, we derive the line
\[
I_{k,s}=(r_{k,s}-1\ge0)\lor(-r_{k,s}\ge0),
\]
starting from the states with the largest level.
Recall that $1\ge0$ is the sum of the two Boolean box axioms of any variable.

\emph{A negative state.} Then $-r_{k,s}=(-s-R_k)+\sum_{j>k}w_j(1-l_{(j)})$
is a nonnegative linear combination of $1$ and Boolean box axioms; we derive $-r_{k,s}\ge0$ and weaken it to $I_{k,s}$.

\emph{A positive state.} Since $s>0$ is an integer, $r_{k,s}-1=(s-1)+\sum_{j>k}w_jl_{(j)}$ is a nonnegative combination of $1$ and Boolean box axioms.

\emph{An undecided state.} Let $l=l_{(k+1)}$, $w=w_{k+1}$, $r=r_{k,s}$, $r_0=r_{k+1,s}$ and $r_1=r_{k+1,s+w}$.
By~\eqref{eq:successors},
\[
r-1=(r_0-1)+w\cdot l,\qquad -r=(-r_0)+w\cdot(-l),
\]
so, inside the context $I_{k,s}\lor(l-1\ge0)$, the two disjuncts of $I_{k+1,s}$ can be turned into the two disjuncts of $I_{k,s}$:
the first one by adding the Boolean box axiom $l\ge0$ with the multiplier $w$, and the second one by adding, with the multiplier $w$, the disjunct $-l\ge0$ of the axiom
{\BOOL} for the variable of $l$ (written as $(l-1\ge0)\lor(-l\ge0)$; we weaken all lines to the common context).
This gives $I_{k,s}\lor(l-1\ge0)$. Symmetrically, using
\[
r-1=(r_1-1)+w\cdot(l-1),\qquad -r=(-r_1)+w\cdot(1-l)
\]
and the line $I_{k+1,s+w}$, we obtain $I_{k,s}\lor(-l\ge0)$.
Adding the disjuncts $l-1\ge0$ and $-l\ge0$ of the two obtained lines gives the false disjunct $-1\ge0$;
removing it, we obtain $I_{k,s}$.

The initial state gives $I_{0,c'}=(h-1\ge0)\lor(-h\ge0)$. The number of steps is proportional to the number of states,
which is $O(m^2)$ by Lemma~\ref{lem:states}, and the coefficients of all remainders are partial sums of the coefficients of $h$.
\end{proof}

\begin{corollary}[binary {\reslp} and {\rescp} are equivalent]\label{cor:reslp-rescp}
Binary daglike {\reslp} polynomially simulates binary daglike {\rescp}; thus these two systems are polynomially equivalent
(with integer or rational coefficients).
\end{corollary}
\begin{proof}
The axioms {\INT} are given by Lemma~\ref{lem:reslp-int}.
The rounding inside a context can be simulated using {\INT} \cite[Note 2.18]{AGH25}:
given $\Gamma\lor(qL-b\ge0)$ for an integer linear form $L$ and an integer $q>0$, let $k=\lceil b/q\rceil$
and take the axiom $(L-k\ge0)\lor(k-1-L\ge0)$; inside the context $\Gamma\lor(L-k\ge0)$,
the sum of $qL-b\ge0$ and $q$ copies of $k-1-L\ge0$ is the false constant inequality $q(k-1)-b\ge0$, which we remove;
the result is $\Gamma\lor(L-k\ge0)$.
Finally, binary {\reslp} with integer coefficients polynomially simulates its version with rational coefficients \cite[Proposition 3.1]{AGH25}.
\end{proof}
Corollary~\ref{cor:reslp-rescp} answers the question of \cite[Section 2.2]{HK06} whether {\rescp} can be polynomially simulated in {\reslp}
(the simulation for coefficients written in unary is proved there).
Like the unary construction of \cite[Remark 2]{HK06}, ours uses daglike reuse essentially:
the line of a state is used by all its predecessors.

For treelike proofs, a balanced version of the case analysis gives a quasipolynomial simulation.
Instead of processing the summands one by one, we split them into two halves, reduce the case analysis on the first half
to a few integer splits of shorter affine functions, and recurse.
\begin{proposition}[treelike integer splits]\label{prop:tree-int}
Let $h$ be an affine function with integer coefficients, and let $m$ be as in Definition~\ref{def:states}.
Then the axiom {\INT} $(h-1\ge0)\lor(-h\ge0)$ has a treelike {\reslp} derivation from the Boolean box axioms and {\BOOL}
of size $(m+2)^{O(\log(m+2))}$ times a polynomial in the size of $h$, both in the unary and in the binary setting.
Consequently, treelike {\reslp} quasipolynomially simulates treelike {\rescp}, both in the unary and in the binary setting.
\end{proposition}
\begin{proof}
Write $D(f)$ for the line $(f-1\ge0)\lor(-f\ge0)$, and $h=c'+\sum_{j=1}^mw_jl_{(j)}$ as in Definition~\ref{def:states};
the constant $c'$ is an integer.
If $c'\ge1$ or $c'+\sum_jw_j\le0$, then $h-1\ge0$ or $-h\ge0$ is a nonnegative combination of $1\ge0$ and the Boolean box axioms,
and $D(h)$ follows by weakening; this covers the case $m=0$.
If $m=1$, then $D(h)$ follows from {\BOOL} for the variable of $l_{(1)}$ in a constant number of steps.

Let $m\ge2$, $\mu=\lfloor m/2\rfloor$ and $K=w_{\mu+1}$. All weights $w_j$ with $j\le\mu$ are divisible by $K$, so
\[
h=c'+KP+H,\qquad P=\sum_{j\le\mu}\frac{w_j}{K}\,l_{(j)},\qquad H=\sum_{j>\mu}w_jl_{(j)},
\]
where $P$ has integer coefficients. Put $R:=R_\mu=\sum_{j>\mu}w_j$.
Then $0\le H\le R\le(m-\mu)K$ follows from the Boolean box axioms and the bound $w_j\le K$ for $j>\mu$.
Let $L=\lfloor(-c'-R)/K\rfloor$ and $U=\lceil(1-c')/K\rceil$; then $L<U$ and $U-L\le m+3$.
For integers $j$, the affine functions $P-j$ and $h_j=c'+Kj+H$ have $\mu$ and $m-\mu$ summands, respectively,
so we can derive the lines $D(P-j)$ and $D(h_j)$ recursively.
\begin{itemize}
\item If $P\le L$, then $h\le0$. Indeed, inside the context $(P-L-1\ge0)\lor(h-1\ge0)$,
the disjunct $L-P\ge0$ of $D(P-L)$ gives $-h\ge0$, since $-h=K(L-P)+(-c'-KL-R)+(R-H)$,
where the constant $-c'-KL-R$ is nonnegative and $R-H$ is a nonnegative combination of Boolean box axioms.
This gives $D(h)\lor(P-L-1\ge0)$.
\item Symmetrically, $h-1=K(P-U)+(KU+c'-1)+H$ turns the disjunct $P-U\ge0$ of $D(P-U+1)$ into $h-1\ge0$,
which gives $D(h)\lor(U-1-P\ge0)$.
\item For every integer $j$ with $L<j<U$, we combine $D(h_j)$, $D(P-j+1)$ and $D(P-j)$:
adding $h_j-1\ge0$ and $K$ times $P-j\ge0$ gives $h-1\ge0$, and adding $-h_j\ge0$ and $K$ times $j-P\ge0$ gives $-h\ge0$.
Weakening the lines to their common contexts, we obtain $D(h)\lor(j-1-P\ge0)\lor(P-j-1\ge0)$, using each of the three lines once.
\end{itemize}
We start with the line $D(h)\lor(P-L-1\ge0)$ and take the lines for $j=L+1,\ldots,U-1$ in turn:
adding the disjunct $j-1-P\ge0$ of the line for $j$ to the disjunct $P-j\ge0$ of the current line gives the false constant $-1\ge0$,
which we remove, and the current line becomes $D(h)\lor(P-j-1\ge0)$.
Finally, the line $D(h)\lor(U-1-P\ge0)$ removes the disjunct $P-U\ge0$ in the same way, and we obtain $D(h)$.

Every recursively derived line is used once, so the derivation is a tree.
It uses $O(m)$ recursive derivations for affine functions with at most $\lceil m/2\rceil$ summands and $O(m)$ other inferences.
Since we recurse only when $-\sum_jw_j<c'\le0$, all thresholds and the constant terms of the recursive calls have absolute values at most $\sum_jw_j$,
and the weights do not grow; hence all numbers in the derivation have absolute values at most $|c'|+2\sum_jw_j+1$.
Hence its size $T(m)$ satisfies $T(m)\le O(m)\,T(\lceil m/2\rceil)+\poly(|h|)$, so that $T(m)=(m+2)^{O(\log(m+2))}\poly(|h|)$.

For the simulation, consider a treelike {\rescp} refutation of size $s$.
In the unary setting, we first round its rational constant terms down as in the proof of Proposition~\ref{prop:lin-to-trop},
which uses the premises of every LP step once and one more axiom {\INT}.
We simulate every rounding as in the proof of Corollary~\ref{cor:reslp-rescp}, which uses its premise once and one axiom {\INT},
and replace every axiom {\INT} by a separate copy of the above derivation.
Since $m\le s$ for every such axiom, the result is a treelike {\reslp} refutation of size $s^{O(\log s)}$.
\end{proof}
It remains open whether treelike {\reslp} polynomially simulates treelike {\rescp}.

\subsection{Tropical resolution and integer splits in {\dualpc}}\label{sec:trop-res}
\cite[Corollary 5.5]{AGH25} proved that {\dualpcres} is polynomially equivalent to {\reslp},
and asked whether the rule {\SUMtr} can be eliminated from {\dualpcres} at a polynomial cost \cite[Section 5.1 and Section 8, item 1]{AGH25}.
The same paper also showed that this rule cannot be simulated ``directly'': its conclusion is not an algebraic combination
of its premises and the Boolean axioms \cite[Theorem 7.5]{AGH25}.
We now show that a daglike derivation, which follows the state diagram, does simulate it (see also Remark~\ref{rem:agh-static}).

The tropical analogue of the line $I_{k,s}$ needs some care, because tropical lines cannot express the negation of an inequality.
The premises of {\SUMtr} say that $f\le0$ or $\rtrns{t}\le0$, and that $f\le0$ or $\rtrns{t'}\le0$.
Writing $r$ for the remainder of a state in the expansion of $\rtrns{t'}$,
we attach to the state the statement ``$f\le0$, or $\rtrns{t}+r\le0$, or $\rtrns{t'}-r<0$''.
If $r\le0$ everywhere (a negative state), the first premise implies it, because $\rtrns{t}\le0$ implies $\rtrns{t}+r\le0$.
If $r>0$ everywhere (a positive state), then the second premise implies it, because $\rtrns{t'}\le0$ implies $\rtrns{t'}-r<0$.
At the initial state $r=\rtrns{t'}$, and the statement becomes the conclusion of the rule.
The strict inequality $\rtrns{t'}-r<0$ is expressed as $\rtrns{t'}-r\le-\eta$, where $\eta>0$ is small enough;
at the end, the constant $\eta$ is eliminated by Lemma~\ref{lem:double}.

\begin{lemma}[{\SUMtr} is derivable]\label{lem:sumtr}
Let $t,t'$ be terms and $f$ a tropical polynomial.
Then {\dualpc} derives $(t\odot t')\oplus f\le0$ from $t\oplus f\le0$ and $t'\oplus f\le0$
by a derivation of size polynomial in the sizes of the premises and the conclusion,
both when all numbers are written in unary and when they are written in binary.
\end{lemma}
\begin{proof}
If $t=\infty$ or $t'=\infty$, the conclusion coincides with one of the premises. Otherwise, let $a=\rtrns{t}$ and $b=\rtrns{t'}$.
Apply Definition~\ref{def:states} to $b=c'+\sum_{j=1}^mw_jl_{(j)}$ (its coefficients of variables are integers, since they are differences of tropical exponents),
let $d$ be the denominator of $c'$ (which is also the denominator of the coefficient of $t'$), and let $\eta=1/d$.
For every state $(k,s)\in D(b)$ with remainder $r=r_{k,s}$, consider the tropical polynomial
\[
H_{k,s}=f\oplus\trns{a+r}\oplus\trns{\eta+b-r}.
\]
We derive $H_{k,s}\le0$ for all states, starting from the largest level.

\emph{A negative state.} Since $r\le0$ on $\{0,1\}^n$, we have $\rtrns{\trns{a+r}}=a+r\le a=\rtrns{t}$,
and Lemma~\ref{lem:compare} gives $H_{k,s}\le f\oplus t$; apply the first premise.

\emph{A positive state.} Since all weights $w_j$ are integers, $s-c'$ is an integer, so $s>0$ implies $s\ge\eta$.
Then $r\ge\eta$ on $\{0,1\}^n$, so $\eta+b-r\le b=\rtrns{t'}$, and Lemma~\ref{lem:compare} gives $H_{k,s}\le f\oplus t'$; apply the second premise.

\emph{An undecided state.} Let $l=l_{(k+1)}$, $K=w_{k+1}$, $r_0=r_{k+1,s}$ and $r_1=r_{k+1,s+K}$, so that
$r=r_0+Kl=r_1-K(1-l)$ by~\eqref{eq:successors}. We have
\begin{eqnarray*}
l^{\odot K}\odot H_{k+1,s}&=&(l^{\odot K}\odot f)\oplus\trns{a+r_0+Kl}\oplus\trns{\eta+b-r_0+Kl},\\
\vl^{\odot K}\odot H_{k+1,s+K}&=&(\vl^{\odot K}\odot f)\oplus\trns{a+r_1+K(1-l)}\oplus\trns{\eta+b-r_1+K(1-l)},
\end{eqnarray*}
up to the cancellation of pairs $x_i\odot\vx_i$.
Here $a+r_0+Kl=a+r$ and $\eta+b-r_0+Kl=\eta+b-r+2Kl\ge\eta+b-r$;
similarly, $a+r_1+K(1-l)=a+r+2K(1-l)\ge a+r$ and $\eta+b-r_1+K(1-l)=\eta+b-r$;
also every term of $l^{\odot K}\odot f$ or $\vl^{\odot K}\odot f$ is at least the corresponding term of $f$.
Therefore, Lemma~\ref{lem:compare} gives
$H_{k,s}\le l^{\odot K}\odot H_{k+1,s}$ and $H_{k,s}\le\vl^{\odot K}\odot H_{k+1,s+K}$,
and Lemma~\ref{lem:cases} gives $H_{k,s}\le0$.

\emph{The initial state.} Since $r_{0,c'}=b$, the line of the initial state is $f\oplus\trns{a+b}\oplus\eta\le0$.
Let $B=\max(1,\lceil\max_{\{0,1\}^n}(a+b)\rceil)$; then Lemma~\ref{lem:compare} gives
$f\oplus\trns{a+b}\le\trns{a+b}\le B$, and Lemma~\ref{lem:double} (with $O(\log(Bd))$ doublings) gives $f\oplus\trns{a+b}\le0$.
Finally, $\trns{a+b}$ and $t\odot t'$ have the same translation, so we can replace one by the other (Section~\ref{sec:translations}).

\emph{Size.} By Lemma~\ref{lem:states}, there are $O((m+1)^2)$ states, and every line contains at most $|f|+2$ terms
(and the auxiliary inequalities provided by Lemmas~\ref{lem:compare} and~\ref{lem:cases}).
All exponents in the derivation are bounded by a constant times the largest exponent in the premises and the conclusion
(the final replacement of $\trns{a+b}$ by $t\odot t'$ may insert pairs $x_i\odot\vx_i$; note that the conclusion may be much longer than the premises).
Every tropical coefficient is the sum of a signed sum of at most two coefficients of the premises,
an integer whose absolute value is polynomial in the sizes of the premises and the conclusion,
and an integer multiple of $\eta$ of absolute value at most $2B$.
Hence its numerator and denominator are polynomially bounded when the premises and the conclusion are written in unary;
in the binary setting, their bit sizes are polynomial.
\end{proof}

\begin{remark}
Every tropical coefficient in this derivation is obtained from \emph{one or two} coefficients of the premises.
This is important in the unary setting: the coefficients of different terms of $f$ may have different denominators
whose least common multiple is exponentially large,
and we never need to bring them to a common denominator.
Our other simulations below also never bring different coefficients to a common denominator.
\end{remark}

\begin{remark}\label{rem:agh-static}
For $t=t'=x$ and $f=x^{\odot2}$, both premises of {\SUMtr} are $x^{\odot2}\oplus x\le0$ and its conclusion is $x^{\odot2}\le0$.
Here $b=x$, the state diagram $D(b)$ consists of the initial state and its two successors, $\eta=1$ and $B=2$,
so the derivation of Lemma~\ref{lem:sumtr} is treelike and has constant size:
one application of Lemma~\ref{lem:cases} with $K=1$, followed by two doublings of Lemma~\ref{lem:double}.
On the other hand, no algebraic combination of $x^{\odot2}\oplus x\le0$ and the Boolean axioms has the form $\Gamma\oplus x^{\odot2}\le0\oplus\Delta$,
where every coefficient of $\Gamma$ is greater than the coefficient of the same monomial in $\Delta$ \cite[Theorem 7.5]{AGH25}.
This is consistent with the polynomial equivalence of {\dualns} and treelike {\dualpc} \cite[Theorem 4.1]{AGH25}:
for every integer $R>0$, a treelike derivation of $p\le q$ yields an algebraic combination of the above form with $p\le q$ replaced by $p^-\le q^+$,
where the coefficients of $p^-$ are at least those of $p$ and the coefficients of $q^+$ are at most those of $q$ plus $1/R$.
Such a loss does not matter in refutations, but by \cite[Theorem 7.5]{AGH25} it cannot be avoided in derivations.
\end{remark}

The same construction, with simpler lines, gives the tropical form of the axiom {\INT} of {\rescp}.
\begin{lemma}[integer splits in {\dualpc}]\label{lem:mppcr-int}
For every affine function $h$ with integer coefficients (including the constant term),
{\dualpc} derives $\trns{h}\oplus\trns{1-h}\le0$ from the Boolean axioms
by a derivation of polynomial size, both in the unary and in the binary setting.
\end{lemma}
\begin{proof}
For every state $(k,s)\in D(h)$ with remainder $r=r_{k,s}$, derive $G_{k,s}\le0$ for $G_{k,s}=\trns{r}\oplus\trns{1-r}$.
For a negative state, $r\le0$ and Lemma~\ref{lem:compare} gives $G_{k,s}\le\trns{r}\le0$.
For a positive state, $s\ge1$, hence $1-r\le0$ and $G_{k,s}\le\trns{1-r}\le0$.
For an undecided state, in the notation of the previous proof,
$l^{\odot K}\odot G_{k+1,s}$ consists of the terms $\trns{r}$ and $\trns{1-r+2Kl}$, and
$\vl^{\odot K}\odot G_{k+1,s+K}$ consists of the terms $\trns{r+2K(1-l)}$ and $\trns{1-r}$,
so Lemmas~\ref{lem:compare} and~\ref{lem:cases} apply. The initial state has $r=h$.
\end{proof}

\section{{\dualpc} is equivalent to resolution over linear inequalities}\label{sec:equiv}
\begin{theoremcopy}[Main Theorem]{th:equiv}
As proof systems for unsatisfiable CNFs (in the dual $\{0,1\}$ encoding for the tropical systems), the following daglike systems are
polynomially equivalent:
\begin{enumerate}
\item {\rescp}, {\reslp}, {\dualpcres}, and {\dualpc} with all numbers written in binary,
\item {\urescp}, {\ureslp}, {\dualpcres}, and {\dualpc} with all numbers written in unary.
\end{enumerate}
Here the tropical coefficients are rational; in the binary linear systems the coefficients may be rational;
in the unary linear systems the coefficients of the variables are integers,
and the constant terms may be either integers or rationals written in unary (both versions are equivalent).
All simulations can be computed in polynomial time.
\end{theoremcopy}

\paragraph{Previous results.}
In the unary setting, {\ureslp} polynomially simulates {\urescp} \cite[Proposition 2]{HK06},
and {\dualpcres} polynomially simulates {\urescp} with small numbers \cite[Corollary 5.3 and the remark after it]{AGH25}.
In the binary setting, {\dualpcres} is polynomially equivalent to {\reslp} \cite[Corollary 5.5]{AGH25}.
\paragraph{Our new results.}
The rule {\SUMtr} is eliminated by Lemma~\ref{lem:sumtr}, and in the binary setting {\rescp} is simulated by {\reslp} by Corollary~\ref{cor:reslp-rescp}.
Thus for numbers written in binary, Theorem~\ref{th:equiv} follows from these two statements and \cite{AGH25}.

In the unary setting, the simulation of {\dualpcres} by {\reslp} in \cite[Theorem 5.4]{AGH25} does not suffice to prove the equivalence,
because it works with rational coefficients and then clears all denominators \cite[Proposition 3.1]{AGH25};
the least common multiple of the denominators of unrelated tropical coefficients can be exponentially large.
We give a translation that rounds every atom (inequality) separately (Section~\ref{sec:trop-to-lin}).
Also, the simulation of the LP rule in \cite[Theorem 5.2]{AGH25} splits the multipliers $\lambda_i$ into bits;
in the unary setting, this works only if the multipliers are small.
Lemma~\ref{lem:conic} below removes this assumption (the result of a nonnegative linear combination of unary forms can be unary
even when all its representations have exponentially large multipliers).
For the sake of uniformity, we give direct simulations that work in both settings: Proposition~\ref{prop:lin-to-trop} in Section~\ref{sec:lin-to-trop}
and Proposition~\ref{prop:trop-to-lin} in Section~\ref{sec:trop-to-lin}; Section~\ref{sec:equiv-proof} combines them into the proof of Theorem~\ref{th:equiv}.

\subsection{From linear inequalities to tropical proofs}\label{sec:lin-to-trop}
For an affine function $g=c+\sum_ia_ix_i$ let $\|g\|_1=|c|+\sum_i|a_i|$.
Every affine inequality $g\ge0$ that holds on the whole real cube $[0,1]^n$ is a nonnegative combination of $1\ge0$ and the Boolean box axioms
with coefficients bounded by $\|g\|_1$: replacing every summand $a_ix_i$ with $a_i<0$ by $|a_i|(1-x_i)-|a_i|$, we obtain
a nonnegative combination of the Boolean box axioms plus a constant, which is nonnegative (its value at the minimizing vertex of the cube);
note that $1\ge0$ is the sum of the two Boolean box axioms of any variable.

\begin{lemma}[nonnegative linear combinations in {\ucp}]\label{lem:conic}
Let $r,h_1,\ldots,h_k$ be affine functions with integer coefficients, and $r=\sum_i\lambda_ih_i$ for some $\lambda_i\in\QQ_{\ge0}$.
Then $r\ge0$ has a {\ucp} derivation from $h_1\ge0,\ldots,h_k\ge0$ and the Boolean box axioms
that uses only additions, multiplications by positive integers, and roundings,
and has size polynomial in the total size of $r,h_1,\ldots,h_k$ written in unary.
\end{lemma}
\begin{proof}
By Cramer's rule applied to a basic solution of the system $r=\sum_i\lambda_ih_i$, there are nonnegative integers $\mu_i$ and an integer $D\ge1$
of polynomial bit size such that $\sum_i\mu_ih_i=Dr$.
We cannot simply compute this sum, because $D$ may be exponentially large.
Instead, we compute it bit by bit, keeping the partial sums close to multiples of $r$,
as Buss and Clote do for an integral combination giving $-1\ge0$ \cite[Section 7, pp.~46--47]{BC96}.
Let $H=1+\|r\|_1+\sum_i\|h_i\|_1$ and, for $j\ge0$,
\[
U_j=\sum_i\left\lfloor\frac{\mu_i}{2^j}\right\rfloor h_i,\qquad L_j=\left\lfloor\frac{D}{2^j}\right\rfloor .
\]
Since $2^j(U_j-L_jr)=(D\bmod2^j)\,r-\sum_i(\mu_i\bmod2^j)\,h_i$, we have $\|U_j-L_jr\|_1<H$.
For all $j$ above the binary length of the $\mu_i$ we have $U_j=0$.
Going down, derive $U_j\ge0$ as $2U_{j+1}+\sum_{i:\,\mbox{\scriptsize bit $j$ of $\mu_i$ is $1$}}h_i\ge0$.
If $D\le H$, continue to $U_0=Dr\ge0$ and divide by $D$ (the rounding is exact because $r$ has integer coefficients).
Otherwise, stop at the largest $j$ with $L_j>H$; then $L_{j+1}\le H$ and $L_j\le 2H+1$.
Since $\|L_jr-U_j\|_1<H$, the inequality $L_jr-U_j+H\ge0$ holds on the real cube and is a nonnegative combination of $1\ge0$ and the Boolean box axioms.
Adding it to $U_j\ge0$ gives $L_jr+H\ge0$, and rounding by $L_j$ gives $r\ge\lceil-H/L_j\rceil=0$
(the constant term of $r$ is an integer and $0<H/L_j<1$).
All derived inequalities $U_j\ge0$ have $\|U_j\|_1\le L_j\|r\|_1+H\le(2H+1)\|r\|_1+H$,
and the intermediate sums of the step from $U_{j+1}$ to $U_j$ have norms at most $2\|U_{j+1}\|_1+\sum_i\|h_i\|_1$.
\end{proof}

We translate a line $\Gamma=\bigvee_{i=1}^s(f_i\ge0)$ of {\rescp} with integer coefficients into the min-plus inequality
$T(\Gamma)\le0$, where
\[
T(\Gamma)\ =\ 1\oplus\trns{-f_1}\oplus\cdots\oplus\trns{-f_s}
\]
(this is the translation of \cite[Section 5.1]{AGH25} with the additional constant~$1$).
The inequality $\trns{-f_i}\le0$ expresses $f_i\ge0$, and the constant $1$ plays the role of the false disjunct $-1\ge0$:
the empty disjunction is translated into the contradictory inequality $1\le0$.

\begin{proposition}\label{prop:lin-to-trop}
When all numbers are written in binary,
{\dualpc} polynomially simulates {\rescp}.
When all numbers are written in unary,
{\dualpc} polynomially simulates {\urescp} (with integer or unary rational constant terms) 
\end{proposition}
\begin{proof}
We first consider proofs where all coefficients are integers, and process the axioms and rules one by one.

\emph{Axioms and structural rules.}
An input clause $l_1+\cdots+l_k-1\ge0$, where $l_j$ are literals read as $x$ or $1-x$, is translated into $1\oplus\trns{1-l_1-\cdots-l_k}\le0$.
We multiply its tropical encoding (I) $1\le l_1\odot\cdots\odot l_k$ (derived from (D) by \cite[Lemma 3.5]{AGH25} if the input uses (D)) by $\trns{-l_1-\cdots-l_k}$,
cancel the pairs $x\odot\vx$ to get $\trns{1-l_1-\cdots-l_k}\le0$, and add the term $1$ on the left.
The translations $1\oplus\trns{-x}\le0$ and $1\oplus\trns{x-1}\le0$ of the Boolean box axioms are given by Lemma~\ref{lem:compare}.
The translation $1\oplus\vx\oplus x\le0$ of {\BOOL} is a weakening of $(01/\!\oplus)$,
and the translation of {\INT} is a weakening of Lemma~\ref{lem:mppcr-int}.
Weakening of a disjunction adds a term on the left.
Disjuncts with the same linear part give terms with the same monomial, of which only the term of the weakest disjunct is kept;
this changes neither the meaning of $T(\Gamma)\le0$ nor the applicability of Lemma~\ref{lem:sumtr}, whose proof works also when $t$ or $t'$ has the same monomial as a term of $f$.
A false constant disjunct $-a\ge0$ with an integer $a\ge1$ is translated into the constant term $a$, which is absorbed, since the constant term of $T(\Gamma)$ is at most~$1$;
so removing it does not change the translation of the line.

\emph{Addition.} To add two disjuncts $f\ge0$ and $g\ge0$ in a common context $\Gamma$,
apply Lemma~\ref{lem:sumtr} to $T(\Gamma)\oplus\trns{-f}\le0$ and $T(\Gamma)\oplus\trns{-g}\le0$
and replace $\trns{-f}\odot\trns{-g}$ by $\trns{-f-g}$.
Multiplying a disjunct by an integer $\alpha\ge1$ takes $O(\log(2+\alpha))$ such additions (repeated doubling).

\emph{Rounding.} Let $L$ be a linear form with integer coefficients, $q\ge1$ and $b$ integers, and $k=\lceil b/q\rceil$.
Given $T(\Gamma)\oplus\trns{b-qL}\le0$ (the translation of $\Gamma\lor(qL-b\ge0)$),
we derive the translation of $\Gamma\lor(L-k\ge0)$. Put $h=k-L$ and $\rho=qk-b$, so that $0\le\rho<q$ and $b-qL=qh-\rho$.
Let $E$ be the left-hand side of the target, $E=T(\Gamma)\oplus\trns{h}$ (recall that the constant term of $T(\Gamma)$ is at most~$1$).
By weakening, we have
\[
E\oplus\trns{qh-\rho}\le0\qquad\mbox{and}\qquad E\oplus\trns{1-h}\le0,
\]
the latter from the integer split $\trns{h}\oplus\trns{1-h}\le0$ of Lemma~\ref{lem:mppcr-int}.
Multiply the active term of the second inequality by $q$ and add it to the active term of the first one (Lemma~\ref{lem:sumtr}); this gives
$E\oplus\trns{q-\rho}\le0$. Since $q-\rho\ge1$ is a constant and the constant term of $E$ is at most~$1$, this inequality is $E\le0$.

\emph{The LP rule.}
Consider an application of the LP rule deriving $\Gamma\lor(g\ge0)$ from $\Gamma\lor(f_i\ge0)$, $i=1,\ldots,k$.
In the binary setting, there are nonnegative integers $\mu_i$ and an integer $D\ge1$ of polynomial bit size with $\sum_i\mu_if_i=Dg$;
derive $\Gamma\lor(Dg\ge0)$ by additions and divide it by $D$ using the rounding.
In the unary setting, perform the {\ucp} derivation of Lemma~\ref{lem:conic} inside the context $\Gamma$
(the Boolean box axioms are weakened to this context); all its numbers are polynomially bounded.

\emph{Rational coefficients.}
In the binary setting, multiply every atom $f\ge0$ by the least positive integer $d_f$ such that $d_ff$ has integer coefficients.
An LP step with multipliers $\lambda_i$ becomes an LP step with multipliers $d_g\lambda_i/d_{f_i}$.
In a rounding, $L$ is integral and only $b$ may be rational; the normalized premise $d_fqL\ge d_fb$ is rounded by $d_fq$,
giving $L\ge\lceil b/q\rceil$. All the scales have polynomial bit size.
In the unary setting, the coefficients of the variables are integers, and we replace every atom $L+c\ge0$ ($L$ linear, $c\in\QQ$)
by the equivalent (on $\{0,1\}^n$) atom $\widehat{L+c}=L+\lfloor c\rfloor\ge0$.
In an LP step $g=\sum_i\lambda_if_i$, we then have
\[
\sum_i\lambda_i\widehat{f_i}+(-\widehat{g}-1)=-\delta\quad\mbox{for a constant}\quad
-\delta=\sum_i\lambda_i\lfloor c_{f_i}\rfloor-\lfloor c_g\rfloor-1\le c_g-\lfloor c_g\rfloor-1<0,
\]
so $-1\ge0$ is a nonnegative combination (with multipliers $\lambda_i/\delta$ and $1/\delta$)
of the integral inequalities $\widehat{f_i}\ge0$ and $-\widehat g-1\ge0$.
Inside the context $\Gamma\lor(\widehat g\ge0)$, the latter inequality is available as a weakening of the axiom {\INT}
$(\widehat g\ge0)\lor(-\widehat g-1\ge0)$; the integral LP step derives the false disjunct $-1\ge0$ in this context,
and removing it gives $\Gamma\lor(\widehat g\ge0)$.
For a rounding, note that $\lceil\lceil b\rceil/q\rceil=\lceil b/q\rceil$.
\end{proof}

\subsection{From tropical proofs to linear inequalities}\label{sec:trop-to-lin}
For a finite term $u$ (in the dual variables), write $\rtrns{u}=L_u+c_u$, where $L_u$ is a linear form with integer coefficients and $c_u\in\QQ$.
For finite terms $u,v$ consider the inequality
\[
A(u,v):\qquad L_u-L_v\ \le\ \lfloor c_v-c_u\rfloor .
\]
Since $L_u-L_v$ takes integer values on $\{0,1\}^n$, $A(u,v)$ is equivalent to $\rtrns{u}\le\rtrns{v}$ on Boolean points;
but, unlike the latter, it has an integer constant term computed from just two tropical coefficients.
We translate a min-plus inequality $p\le q$ into the set of disjunctions (``columns'')
\[
C_v(p)\ =\ \bigvee_{u}A(u,v),\qquad\mbox{one for every finite term $v$ of $q$,}
\]
where $u$ ranges over the finite terms of $p$.
At a Boolean point, $p\le q$ holds if and only if every column holds. If $q=\infty$, there are no columns;
if $p=\infty$ and $q$ has a finite term, the column of this term is the empty (false) disjunction.
This is the translation of \cite[Section 5.2]{AGH25} with every atom rounded separately.
Different terms may give the same atom (for example, terms whose monomials differ by factors $x_i\odot\vx_i$);
since a column is a set of atoms, when an atom is replaced below, we keep it in the context if another term still needs it.

\begin{proposition}\label{prop:trop-to-lin}
{\reslp} polynomially simulates {\dualpc} when all numbers are written in binary,
and {\ureslp} (with integer constant terms) polynomially simulates {\dualpc} when all numbers are written in unary.
\end{proposition}
\begin{proof}
We translate every line of an {\dualpc} refutation into its columns and show how to derive them.
In addition to the rules of {\reslp}, we use \emph{integer slack}: an atom $L\le a$ can be weakened to $L\le a'$ for an integer $a'\ge a$
by adding $(a'-a)$ copies of $1\ge0$.

\emph{Axioms.} The translation of the encoding (I) $1\le l_1\odot\cdots\odot l_k$ of a clause is the clause inequality
(if the refutation uses the encoding (D), we first derive (D) from (I) in {\dualpc} \cite[Lemma 3.5]{AGH25}, so that it starts from (I)).
The axioms $(01/\!\odot)$ are translated into the trivial inequality $0\le0$,
which is derived by adding the opposite Boolean box axioms to the two disjuncts of {\BOOL}.
The axiom $x\oplus\vx\le0$ is translated into $(x\le0)\lor(-x\le-1)$, which is {\BOOL},
and $0\le x\oplus\vx$ is translated into the two Boolean box axioms.
The axiom $0\le0$ is translated into $0\le0$, and {\WEAK} has no columns.

\emph{Multiplication by a term.} Multiplying both sides by a finite term $t$ adds $L_t$ and $c_t$ to every term, which leaves every atom
$A(u,v)$ unchanged; multiplying by $\infty$ gives an instance of {\WEAK}.

\emph{Minimum.} Let the rule derive $p\oplus p'\le q\oplus q'$. A finite term $v$ of $q\oplus q'$ comes (with the same coefficient) from $q$ or from $q'$,
say from $q$. Take the column $C_v(p)$ and weaken it by the atoms $A(u',v)$ for the terms $u'$ of $p\oplus p'$ whose monomials do not occur in $p$.
If a term $u$ of $p$ was replaced in $p\oplus p'$ by a term $u'$ with the same monomial and a smaller coefficient, then
$A(u',v)$ follows from $A(u,v)$ by integer slack.

\emph{Transitivity.} Let the rule derive $p\le r$ from $p\le h$ and $h\le r$.
Since $\lfloor c_t-c_u\rfloor+\lfloor c_v-c_t\rfloor\le\lfloor c_v-c_u\rfloor$, the sum of $A(u,t)$ and $A(t,v)$, plus integer slack, is $A(u,v)$.
Fix a finite term $v$ of $r$. In the column $C_v(h)$, we replace the atoms $A(t,v)$ one by one by the disjunctions $C_t(p)$:
weaken $C_t(p)$ by the remaining disjuncts of the current column,
and add its atoms $A(u,t)$, one by one, to the atom $A(t,v)$ of the current column (weakened to the common context).
When all terms $t$ of $h$ are processed, we obtain $C_v(p)$ (if some $C_t(p)$ is empty, it yields the required column by weakening).

\emph{The last line.} For a contradictory inequality $p\le q$, let $p_1,\ldots,p_m$ be the finite terms of $p$
(if $m=0$, the column of the finite constant term of $q$ is empty and we are done).
For $j\ne i$, let $[p_j<p_i]$ denote the atom $L_{p_j}-L_{p_i}\le\lceil c_{p_i}-c_{p_j}\rceil-1$,
which expresses $\rtrns{p_j}<\rtrns{p_i}$ on Boolean points; for $j=i$ this atom is the false constant inequality $0\le-1$.
Since $q$ contains a term $v_i$ with the monomial of $p_i$ and a smaller coefficient,
$\lfloor c_{v_i}-c_{p_j}\rfloor\le\lceil c_{p_i}-c_{p_j}\rceil-1$, so the column $C_{v_i}(p)$ gives the disjunction
$E_i=\bigvee_{j\ne i}[p_j<p_i]$ by integer slack (after removing the false diagonal atom).
Now eliminate the indices one by one: for every $i<m$, replace the atom $[p_m<p_i]$ of $E_i$ using $E_m$, as in the simulation of transitivity;
this is possible because $(\lceil a\rceil-1)+(\lceil b\rceil-1)\le\lceil a+b\rceil-1$,
so the sum of $[p_j<p_m]$ and $[p_m<p_i]$ is $[p_j<p_i]$ up to integer slack.
The diagonal atoms $[p_i<p_i]$ are false and are removed.
We obtain the disjunctions $E_1,\ldots,E_{m-1}$ over the indices $1,\ldots,m-1$;
continuing, we eventually obtain $E_1$ over the single index $1$, which is the empty disjunction.

\emph{Size.} Every constant term in the simulation is determined by two tropical coefficients and integer slack,
and every coefficient of a variable is a signed sum of at most four tropical exponents (of a variable and its dual in two terms).
Hence all numbers are polynomially bounded in the unary setting and have polynomial bit size in the binary setting,
and the number of steps is polynomial in the number of terms in the original proof.
\end{proof}

\subsection{Formal proof of the main simulation theorem and discussion}\label{sec:equiv-proof}
\begin{theorem}[Main Theorem]\label{th:equiv}
As proof systems for unsatisfiable CNFs (in the dual $\{0,1\}$ encoding for the tropical systems), the following daglike systems are
polynomially equivalent:
\begin{enumerate}
\item {\rescp}, {\reslp}, {\dualpcres}, and {\dualpc} with all numbers written in binary,
\item {\urescp}, {\ureslp}, {\dualpcres}, and {\dualpc} with all numbers written in unary.
\end{enumerate}
Here the tropical coefficients are rational; in the binary linear systems the coefficients may be rational;
in the unary linear systems the coefficients of the variables are integers,
and the constant terms may be either integers or rationals written in unary (both versions are equivalent).
All simulations can be computed in polynomial time.
\end{theorem}
\begin{proof}
In both settings, {\reslp} is a subsystem of {\rescp} (the axiom {\BOOL} is an instance of {\INT}), and
{\dualpc} is a subsystem of {\dualpcres}, which is simulated by {\dualpc} by Lemma~\ref{lem:sumtr}.
Proposition~\ref{prop:lin-to-trop} gives the simulation of {\rescp} (respectively, {\urescp}) by {\dualpc},
and Proposition~\ref{prop:trop-to-lin} gives the simulation of {\dualpc} by {\reslp} (respectively, {\ureslp} with integer constant terms).
\end{proof}

\begin{remark}[the simulations of \cite{HS26}]\label{rem:hs26}
\cite[Theorems 4.9 and 4.11]{HS26} proved that binary daglike {\dualpc} polynomially simulates {\lnp},
and polynomially simulates {\cp} if certain ``division axioms'' are added.
Theorem~\ref{th:equiv} subsumes both results:
binary {\dualpc} simulates {\rescp}, which contains {\cp}, and {\reslp}, which polynomially simulates the disjunctive extension of {\lnp} \cite[Proposition 1]{HK06};
in particular, the division axioms are not needed.
\end{remark}

\begin{proposition}[integral tropical coefficients]\label{prop:integral}
Let $\pi$ be an {\mppc} derivation of an inequality with integer coefficients from inequalities with integer coefficients.
Then there is an {\mppc} derivation of the same inequality from the same premises with integer coefficients and the same exponents,
of size polynomial in the size of $\pi$ (in either encoding).
In particular, {\dualpc} refutations can be made integral at a polynomial cost in the unary and in the binary setting.
\end{proposition}
\begin{proof}
For $\theta\in[0,1)$ and $c\in\QQ$, let $R_\theta(c)=\lfloor c+\theta\rfloor$ and $R_\theta(\infty)=\infty$;
for an inequality $p\le q$, let $R_\theta(p\le q)$ be the result of applying $R_\theta$ to all its coefficients.
Since $R_\theta$ is monotone, it commutes with taking minima; it does not change integers; and
\begin{equation}\label{eq:phase}
R_\theta(a+c)=\lfloor a+\theta\rfloor+R_{\theta'}(c)\qquad\mbox{for $\theta'=a+\theta-\lfloor a+\theta\rfloor\in[0,1)$.}
\end{equation}
For an inequality with $\mu$ finite coefficients, $R_\theta$ changes its value at no more than $\mu$ points $\theta\in[0,1)$;
hence there are at most $\mu+1$ distinct inequalities $R_\theta(p\le q)$, $\theta\in[0,1)$.
We derive \emph{all} of them for every line of $\pi$, by induction along $\pi$.
Fix a line and $\theta$.
Integral premises and $0\le0$ do not change, and $R_\theta(p\le\infty)$ is an instance of {\WEAK}.
If the line is obtained by the minimum rule or by transitivity, then $R_\theta$ of the line is obtained by the same rule from $R_\theta$ of the premises,
taken \emph{with the same $\theta$} (for transitivity, the middle polynomial of both premises becomes the same polynomial).
If the line is obtained by multiplication by a finite term $a\odot m$, then by~\eqref{eq:phase}, $R_\theta$ of the line is obtained from
$R_{\theta'}$ of the premise by multiplication by the integral term $\lfloor a+\theta\rfloor\odot m$.
Since the derived lines at different $\theta$ coincide whenever they have the same rounding, the derivation contains at most $\mu+1$ versions
of every line. The last line is integral, so its rounding is itself.

For the last claim, one can either assume that the last line is $1\le0$ \cite[Theorem 3.8]{AGH25},
or use the simulations of Theorem~\ref{th:equiv}, which produce integral tropical coefficients.
\end{proof}
\cite[Proposition 7.9]{AGH25} proved that daglike {\dualpc} with integer coefficients polynomially simulates {\dualpc} with rational coefficients in the binary setting,
by raising all terms to the tropical power $\gamma$, the least common multiple of all denominators;
this multiplies all exponents by $\gamma$ and is not polynomial in the unary setting.
For the static systems {\mpns} and {\dualns}, rational coefficients are necessary already for the system $x^{\odot2}=1$ with the Boolean axioms \cite[Propositions 7.6 and 7.7]{AGH25}.
For {\dualns}, the same holds on every CNF that does not contain the empty clause:
at the point where all variables and their duals equal $1/2$, every axiom $p\le q$ (in either encoding of the clauses) satisfies $p\le q+1/2$,
and hence so does every tropical combination of the axioms,
whereas a contradictory inequality $p\le q$ with integer coefficients satisfies $q\le p-1$ and $q<\infty$ at every point.

\begin{proposition}[individually encoded rational coefficients]\label{prop:rational}
Let $p_1,\ldots,p_n$ be the first $n$ primes, $w(x)=\sum_ix_i/p_i$, and consider the predicate $w(x)\ge w(y)$ on $\{0,1\}^{2n}$.
It is expressed by the inequality $\sum_ix_i/p_i-\sum_iy_i/p_i\ge0$ whose coefficients have polynomial unary size if every rational is written separately,
while every equivalent (on $\{0,1\}^{2n}$) disjunction of inequalities with integer coefficients has unary size $\Omega(2^n)$.
\end{proposition}
\begin{proof}
All the sums $w(x)$, $x\in\{0,1\}^n$, are distinct (clear the denominators and reduce modulo each $p_i$).
For every value $\alpha$ of $a\cdot x$, the set of points $(x,y)$ satisfying an inequality $a\cdot x+b\cdot y\ge c$ with $a\cdot x=\alpha$ is a combinatorial rectangle;
so this inequality defines a union of at most $1+\|a\|_1$ rectangles.
A rectangle contained in the predicate covers at most one diagonal point $(x,x)$:
if it contained $(x,x)$ and $(y,y)$ for $x\ne y$, it would contain $(x,y)$ and $(y,x)$, but one of $w(x)\ge w(y)$ and $w(y)\ge w(x)$ is false.
Hence $2^n$ rectangles are needed to cover the diagonal.
\end{proof}
Proposition~\ref{prop:rational} illustrates the remark of \cite[Section 5, item (5)]{HK06} that, unlike in the binary setting,
the difference between integer and rational coefficients may matter in the unary setting:
our unary linear systems have integer coefficients of the variables.
In the tropical setting the issue does not arise, because the coefficients of the variables become the tropical exponents, which are integers.

\begin{remark}[arbitrary tropical premises]\label{rem:general-premises}
Theorem~\ref{th:equiv} extends to refutations of arbitrary min-plus inequalities $p\le q$ in the dual variables
(together with the Boolean axioms), if the input of the linear systems consists of their columns $C_v(p)$.
The simulation of Proposition~\ref{prop:trop-to-lin} works as is.
In the other direction, we derive the translation of every column of $p\le q$ as follows.
Weaken $p\le q$ to $p\le v$, multiply it by $\trns{-\rtrns{v}}$, cancel the pairs and add the constant $1$ on the left.
The term obtained from $u$ represents $\rtrns{u}-\rtrns{v}=h-\rho$, where $h$ is the integral form with $A(u,v)\Leftrightarrow(h\le0)$ and $0\le\rho<1$.
If $\rho>0$, let $E$ be the left-hand side with this term replaced by $\trns{h}$;
weakening the current line and the integer split $\trns{h}\oplus\trns{1-h}\le0$ gives $E\oplus\trns{h-\rho}\le0$ and $E\oplus\trns{1-h}\le0$,
Lemma~\ref{lem:sumtr} gives $E\oplus(1-\rho)\le0$, and Lemma~\ref{lem:double} gives $E\le0$.
Rounding the terms one by one, we obtain the translation of the column.
\end{remark}

\begin{remark}\label{rem:mixed-compose}
It is not difficult to see that on CNFs, the two mixed encodings of daglike {\dualpc} (unary exponents with binary coefficients,
and binary exponents with unary coefficients) are polynomially equivalent to the unary one.
By Theorem~\ref{th:equiv}, the question whether binary daglike {\dualpc} is polynomially equivalent to unary daglike {\dualpc} on CNFs
is the question whether {\rescp} is polynomially equivalent to {\urescp}.
For {\cp} the corresponding question is open as well \cite[Section 7]{BC96}:
it is known only that coefficients of polynomial bit size suffice \cite[Proposition 3]{CCT87}, \cite[Section 8]{BC96}, \cite[Theorem 6.3.3(ii)]{Kra19} (see the discussion in \cite[Section 1]{HS26}).
In contrast, for {\dualns} and treelike {\dualpc} refutations of CNFs, the unary and the binary settings are polynomially equivalent
\cite[Corollaries 3.7 and 3.21]{HS26}.
\end{remark}

\section{Lower bounds without Boolean axioms}\label{sec:nonboolean}
For inputs that are not CNFs, superpolynomial lower bounds for static tropical proofs are known:
\cite[Theorem 7.16]{AGH25} proved that the size of {\dualns} refutations of the tropical binomial
$x^{\odot k}=c$ (for $c\notin\{0,k\}$) is greater than $k$; for example, $x^{\odot 2^n}=-1$ has short binary daglike {\dualpc} refutations
(raise $0\le x$ to the power $2^n$ by \cite[Lemma 3.6]{AGH25}),
while its {\dualns} refutations have size greater than $2^n$.
These bounds, like the other lower bounds for tropical proofs in \cite{GrPo18,HS26}, are for static or treelike refutations.
As far as we know, lower bounds for daglike tropical refutations followed from known results only in two cases:
for the $\{0,\infty\}$ encoding of the truth values, where daglike {\dualpc} is polynomially equivalent to {\resinfty} \cite[Corollary 6.4]{AGH25}
and inherits the lower bounds for bounded-depth Frege \cite{PBI93,KPW95}, and for the system of Grigoriev and Podolskii \cite{GrPo18} discussed below.

In Section~\ref{sec:telescope}, we give a family of min-plus systems (without the Boolean axioms) with exponential lower bounds in unary daglike {\mppc} over $\QQi$.
In particular, it shows that unary coefficients or unary exponents can make daglike proofs exponentially longer;
for CNFs this is open (see Remark~\ref{rem:mixed-compose}).
In Section~\ref{sec:rescp-nobox}, we take CNFs whose translations have no integer solutions even without the Boolean box axioms,
and prove exponential lower bounds for them in daglike {\rescp} without these axioms.

\subsection{A telescopic system}\label{sec:telescope}
Consider the following system $T_n$ over $\QQi$ in the variables $x_0,\ldots,x_n,z$:
\[
x_0\odot z=1,\qquad x_{i+1}=x_i^{\odot2}\quad(0\le i<n),\qquad 1\odot x_n\le x_n .
\]
The first equation forces $x_0$ and $z$ to be finite, the next ones force $x_n$ to be finite, and the last inequality is then false; so $T_n$ has no roots.
Note that the last inequality alone is \emph{not} contradictory: it has the root $x_n=\infty$.

This is a tropical version of the ``telescopic system'' $1-YX_1,\ X_1^2-X_2,\ \ldots,\ X_{n-1}^2-X_n,\ X_n$ of Lazard, Mora and Philippon (see \cite{Bro87,GV01});
Grigoriev and Vorobjov \cite{GV01} showed that refutations of the latter require degree $2^{n-1}$ in the Positivstellensatz proof system
and length $2^{n-1}$ in the Positivstellensatz calculus.
Grigoriev and Podolskii \cite[Section 4.6]{GrPo18} adapted this system to tropical polynomials (its min-plus version is \cite[Remark 4.26]{GrPo18})
and showed that its static certificates require exponential degree; $T_n$ is a variant of their system.
Together with the estimate on the degrees along the paths in the proof of \cite[Theorem 4.1]{AGH25},
their result already implies an exponential lower bound on the size of daglike {\mppc} refutations of their system with exponents written in unary, which somehow has been overlooked in \cite{AGH25}.
Our direct proof gives more.
The constant $1$ in the first equation allows us to bound the size also in terms of the coefficients, independently of the encoding of the exponents;
a degree bound cannot give this, and for the system of \cite{GrPo18} no such bound holds: squaring as in the proof below refutes it in $O(n)$ lines whose coefficients are all $0$ or $1$.
Our proof for unary exponents is a tropical version of the argument of \cite{GV01}: the point used in it corresponds to their substitution of Laurent polynomials.

\begin{theorem}\label{th:telescope}
The system $T_n$ has a daglike {\mppc} refutation with $O(n)$ lines and $O(n^2)$ bits in the binary encoding.
Every daglike {\mppc} refutation of $T_n$ has size $\Omega(2^n)$ if either the coefficients or the exponents are written in unary
(with no restriction on the encoding of the other numbers).
\end{theorem}
\begin{proof}
\emph{Upper bound.} We derive $x_i\odot z^{\odot2^i}\le2^i$ by induction on $i$, starting with the input $x_0\odot z\le1$.
An inequality $A\le B$ between terms can be squared: multiplying it by $A$ and by $B$ and using transitivity gives $A^{\odot2}\le B^{\odot2}$;
squaring $x_i\odot z^{\odot2^i}\le2^i$ and substituting $x_{i+1}\le x_i^{\odot2}$ gives $x_{i+1}\odot z^{\odot2^{i+1}}\le2^{i+1}$.
Finally, multiply $1\odot x_n\le x_n$ by the term $z^{\odot2^n}$, multiply $x_n\odot z^{\odot2^n}\le2^n$ by the constant term $1$, and take the minimum of the results:
\[
1\odot x_n\odot z^{\odot2^n}\ \le\ x_n\odot z^{\odot2^n}\ \oplus\ (2^n+1)
\]
is contradictory. Every line has $O(1)$ terms of bit size $O(n)$.

\emph{Lower bound.} %
For $t\ge0$, consider the point
\[
z=-t,\qquad x_i=2^i(1+t)\quad(0\le i\le n)
\]
(other variables, if any, are set to $0$). At this point all inputs except $1\odot x_n\le x_n$ hold, and the right-hand side of the latter has value $2^n(1+t)$.
Start from the last line of the refutation, whose right-hand side has value at most its finite constant term $b$, and follow false lines backwards:
at a minimum, choose the premise whose right-hand side attains the value of the right-hand side of the conclusion;
at a transitivity $p\le h\le r$, choose $h\le r$ if it is false and $p\le h$ otherwise.
Neither choice increases the value of the right-hand side.
At a multiplication by a term with coefficient $a$ and exponent $v$ of $z$, the value of the term is at least $a-tv$,
so moving to the premise adds at most $-a+tv\le\max(0,-a)+tv$ to the value of the right-hand side.
The path ends at a false input, which is $1\odot x_n\le x_n$. Thus for some path $\gamma_t$ in the refutation,
\[
2^n(1+t)\ \le\ b+\sum_{s\in\gamma_t}\max(0,-a_s)+t\sum_{s\in\gamma_t}v_s,
\]
where the sums are over the multiplications on the path.
For $t=0$, this gives the lower bound for unary coefficients.
Since the refutation has finitely many paths, some path satisfies this inequality for infinitely many integers $t$, hence $\sum_{s\in\gamma}v_s\ge2^n$;
this gives the lower bound for unary exponents.
(If the multiplying terms are not written down, a finite term of the right-hand side of the multiplied line determines the coefficient $a$,
and its exponent of $z$ bounds $v$.)
\end{proof}

It is not difficult to see that in the static or treelike cases, exponential lower bounds hold regardless of the encoding of numbers:
every {\mpns} refutation of $T_n$ contains at least $2^n$ multiplied copies of the input inequalities,
and hence every treelike {\mppc} refutation has at least $2^n$ leaves that are input inequalities, by the construction in the proof of \cite[Theorem 4.1]{AGH25}.
The following argument follows the monomial-graph idea of \cite{HS26}; we spell out the walk directly, without introducing that notation, to keep the proof self-contained.
For an exponent vector $e=(u_0,\ldots,u_n,v)$, let $c_e$ be its coefficient in the right-hand polynomial of the {\mpns} refutation.
Start at the constant monomial $e=0$, whose coefficient is finite.
At a current monomial $e$, choose a multiplied input whose right-hand term attains the minimum coefficient $c_e$, and let its left-hand term have exponent vector $e'$.
Since the refutation is contradictory, $c_{e'}$ is finite and strictly smaller than the coefficient of this left-hand term, so the walk can continue from $e'$.
A multiplied axiom $0\le0$ cannot contribute the chosen right-hand coefficient, since its left-hand term is the same and would contradict this strict inequality; a multiplied axiom $p\le\infty$ has no finite right-hand term.

At the point $z=0$, $x_i=2^i$, both sides of every equation of $T_n$ have equal values, and multiplication preserves this equality.
On a step using an equation, the selected left-hand term therefore has value $c_e+\sum_i2^iu_i$.
Since its coefficient is strictly greater than $c_{e'}$, we obtain
\[
c_{e'}+\sum_i2^iu_i'
<c_e+\sum_i2^iu_i.
\]
Here each monomial has a fixed right-hand coefficient $c_e$, so revisiting a monomial would revisit the same term value.
Consequently, a walk using only equations cannot revisit a monomial.
Since the walk never stops and the refutation is finite, it must use the input $1\odot x_n\le x_n$.

Notice that the exponent quantity $v-\sum_i2^iu_i$ does not change along either kind of equation.
Hence $v=\sum_i2^iu_i$ holds along the walk until $1\odot x_n\le x_n$ is first used.
When this input is used, the current monomial has $u_n\ge1$, hence $v\ge2^n$.
Every step changes $v$ by at most one, so the walk visits at least $2^n$ distinct right-hand monomials, requiring at least $2^n$ distinct multiplied copies of inputs.

With the Boolean axioms, $x_n\le1$ has a derivation with a constant number of steps, and $T_n$ has a short refutation.

\subsection{Resolution over cutting planes without the Boolean box axioms}\label{sec:rescp-nobox}
The roots of the proof system {\cp} lie in integer linear optimization \cite{Gom58,Chv73},
and it refutes every system of linear inequalities that has no \emph{integer} solutions \cite{Chv73,Sch80}.
In particular, as observed, e.g., in \cite[Section 6.3.2]{Wig19},
{\cp} refutes the translation (Section~\ref{sec:linear}) of an unsatisfiable CNF even without the Boolean box axioms,
since this translation is still unsolvable over the integers (see the discussion before Theorem~\ref{th:nobox-equiv}).
However, the size of refutations can change exponentially, already for {\cp}, as we will show below.

Consider the systems {\rescp} and {\reslp} of Section~\ref{sec:linear} without the Boolean box axioms:
their axioms are the input inequalities and the integer splits {\INT} or, respectively, the Boolean splits {\BOOL}.
Both systems are sound for integer values of the variables and, using the axioms {\BOOL}, polynomially simulate resolution.
Treelike {\rescp} without the Boolean box axioms is polynomially equivalent to the Stabbing Planes system on every system of linear inequalities \cite{Stabbing}.

In this Section~\ref{sec:rescp-nobox}, we prove the following theorem:
\begin{theoremcopy}{th:nobox}
There are explicit unsatisfiable 3-CNFs $G_n$ of size $L$ such that 
the translation of $G_n$ to inequalities \emph{without the Boolean box axioms} has no integer solutions,
but every daglike {\rescp} refutation of $G_n$ (without these axioms)
has $2^{L^{\Omega(1)}}$ lines, regardless of the coefficients, 
even if the axioms $x\ge0$ are kept for all variables.
With the Boolean box axioms (in fact, with the axioms $x\le1$ for some of the variables), $G_n$ has polynomial-size {\ucp} refutations.
\end{theoremcopy}
The tools are in Section~\ref{sec:scales}, and the proof is in Section~\ref{sec:nobox-proof}.

\subsubsection{Choosing the truth encodings}\label{sec:scales}
We represent every variable $y_i$ of a 3-CNF $F$ by a variable $P_i$ and its negation by a dual variable $Q_i$;
true is encoded by a positive value $w_i$ and false by $0$, so that $(P_i,Q_i)$ is $(w_i,0)$ if $y_i$ is true and $(0,w_i)$ if $y_i$ is false.
Thus every variable may have its own ``\emph{truth encoding}'' $\{0,w_i\}$ instead of the usual $\{0,1\}$.
The values $w_i$ are not part of the system of inequalities for which we prove the lower bound:
this system is the translation of the 3-CNF $G(F)$ of Section~\ref{sec:nobox-proof} without the Boolean box axioms,
and none of its variables, constants or inequalities refers to the $w_i$.
They only describe the integer points that we use in our proof
(in the proof of Theorem~\ref{th:nobox-equiv}, the point $\rho_\sigma(y)$ gives an integer value to every variable of $G(F)$,
for every assignment $y=(y_i)_i$ to the variables of $F$ and every choice $\sigma$ of the truth encodings);
at such a point, all inequalities of the system hold except the translations of the clauses of $F$ that $y$ falsifies.

Our encoding of $F$ by a 3-CNF $G(F)$ allows every truth encoding with $w_i=2^{\sigma_i}$ and $1\le \sigma_i\le T$, where $T$ is polynomial in the size of $F$,
and we choose the truth encodings after seeing the refutation.
As a result, refutations of $G(F)$ in daglike {\rescp} without the Boolean box axioms (counting lines) and in daglike {\ureslp} without the Boolean box axioms
are polynomially equivalent to {\resinfty} refutations of $F$ (Theorem~\ref{th:nobox-equiv}):
on these inputs, rounding and integer splits give no advantage over Boolean splits, as in Theorem~\ref{th:equiv}.

\begin{remark}
In the dual encoding of CNFs for {\dualpc}, the Boolean axiom $x\odot\vx=1$ $(01/\!\odot)$ fixes the truth encoding of a Boolean variable, as the Boolean box axiom $x\le1$ does for {\rescp}.
One could check that the same method applies to daglike {\mppc} if the truth encodings are not fixed:
there are encodings of CNFs by min-plus inequalities of degree two, whose variables take polynomially many dyadic values in $[0,1]$,
on which daglike {\mppc} is polynomially equivalent to {\resinfty} regardless of the numbers used in the proofs;
this gives lower bounds of the form $2^{L^{\Omega(1)}}$ on the number of terms in daglike {\mppc} refutations.
\delayproofs{Theorem~\ref{th:bounded} and Corollary~\ref{cor:bounded-php}}
\end{remark}

We choose the truth encodings after seeing the {\rescp} refutation, so that every inequality in it,
evaluated at the point that encodes an assignment $y$ to the variables of $F$, becomes a function of $y$ computed by a small decision tree.
The refutation does not remain a {\rescp} refutation: its lines become disjunctions of such functions of $y$,
every inference remains sound for all $y\in\{0,1\}^N$, and Lemma~\ref{lem:trees-to-res} translates the result into a {\resinfty} refutation of $F$
(cf. the proof of Theorem~\ref{th:nobox-equiv}).
Thus, as random restrictions do in lower bounds for bounded-depth Frege systems \cite{PBI93,KPW95}, the truth encodings simplify every line of a given refutation.

Lemma~\ref{lem:scales} below makes this precise; we first explain its statement.
At the point that encodes $y$, an inequality of the refutation becomes $f(y)\ge0$ or $f(y)>0$ for an affine function $f(y)=\beta+\sum_ic_iy_i$,
that is, a threshold function of~$y$.
Part~(a) of the lemma says that a threshold function with well separated weights $c_i$ is easy:
if the nonzero $|c_i|$, in decreasing order, decrease by factors greater than~$2$, then every weight exceeds the sum of the smaller ones
(such weights are called \emph{superincreasing}),
and the variables decide the inequality one by one in this order, as in the greedy algorithm for subset sum with superincreasing weights,
which underlies the ``good old'' knapsack cryptosystem of Merkle and Hellman \cite{MH78};
a few exceptional variables can be queried first, at the cost of a factor of two each.

Part~(b) chooses the truth encodings.
Consider all inequalities in the refutation one by one.
Their coefficients are fixed, but the point that encodes $y$ depends on the truth encodings, and so do the weights~$c_i$.
For example, $P_i=w_iy_i$ and $Q_i=w_i(1-y_i)$ at this point, so an inequality $3P_i-Q_i\ge0$ becomes $4w_iy_i-w_i\ge0$, and the weight of $y_i$ is $4w_i=4\cdot2^{\sigma_i}$.
In general, in the $h$-th inequality of the refutation,
the weight of $y_i$ depends only on the exponent $\sigma_i$ of the truth encoding of $y_i$,
since only the variables introduced for $y_i$ depend on $y_i$, and their values depend only on $y_i$ and $\sigma_i$
(the constant term may depend on all exponents); we denote this weight by $\varphi_{h,i}(\sigma_i)$.
In the proof of Theorem~\ref{th:nobox-equiv}, $\varphi_{h,i}(\sigma)=a2^\sigma+b(4^\sigma+1)$, where the numbers $a$ and $b$ depend on the $h$-th inequality but not on~$\sigma$.
The only assumption on the values of $\varphi_{h,i}$ is that, for each $h,i$ and every $w>0$,
at most $K$ exponents $\sigma$ give $|\varphi_{h,i}(\sigma)|\in[w/4,4w]$;
exponential functions such as $a2^\sigma$ have this property.
Then, for random exponents, two given weights are within a factor of four of each other with probability at most $K/|R|$,
so every inequality has only a few exceptional variables.
The proof chooses the exponents one by one by the method of conditional probabilities (see \cite[Section~16.1]{AS08}).
A random choice would suffice for the lower bound, which only needs good exponents to exist.
We make the choice even deterministic so that Theorem~\ref{th:nobox-equiv} gives $p$-simulations
(that is, polynomial simulations that are computable in polynomial time). %

\begin{lemma}\label{lem:scales}
\begin{enumerate}[(a)]
\item Let $f(y)=\beta+\sum_{i=1}^Nc_iy_i$ with rational $\beta$ and $c_i$, and let $B\subseteq\{1,\ldots,N\}$.
If the nonzero numbers $|c_i|$ with $i\notin B$, listed with repetitions in decreasing order, decrease by factors greater than~$2$,
then each of the predicates $f(y)\ge0$ and $f(y)>0$ of $y\in\{0,1\}^N$ can be computed by a decision tree with at most $2^{|B|}(N+1)$ leaves.
\item Let $R$ be a finite set of integers, and let $\varphi_{h,i}\colon R\to\QQ$ ($1\le h\le M$, $1\le i\le N$) be functions such that,
for all $h$, $i$ and $w>0$, at most $K$ numbers $\sigma\in R$ satisfy $w/4\le|\varphi_{h,i}(\sigma)|\le4w$.
If $|R|\ge KN^2$, then there are $\sigma\in R^N$ and sets $B_h\subseteq\{1,\ldots,N\}$ with $\sum_h2^{|B_h|}<2M$ such that,
for every $h$ and all distinct $i,i'\notin B_h$ with $\varphi_{h,i}(\sigma_i)\neq0$ and $\varphi_{h,i'}(\sigma_{i'})\neq0$,
the numbers $|\varphi_{h,i}(\sigma_i)|$ and $|\varphi_{h,i'}(\sigma_{i'})|$ are more than a factor of four apart.
Such $\sigma$ and $B_h$ can be computed in time polynomial in $M$, $N$, $|R|$ and the bit size of the values $\varphi_{h,i}(\sigma)$.
\end{enumerate}

\medskip
In particular, for this $\sigma$ and arbitrary rationals $\beta_h$, each of the inequalities $\beta_h+\sum_i\varphi_{h,i}(\sigma_i)y_i\ge0$ and $\beta_h+\sum_i\varphi_{h,i}(\sigma_i)y_i>0$ of~$y$
can be verified by a decision tree (with variables $y_i$) that has fewer than $2M(N+1)$ leaves.
\end{lemma}
\begin{proof}
(a) Query the variables $y_i$ with $i\in B$ first, which gives at most $2^{|B|}$ branches.
On each branch, complement the remaining variables with negative coefficients (adjusting the constant term),
so that the remaining nonzero coefficients are positive, and order them decreasingly.
Since they decrease by factors greater than two, each of them exceeds the sum of the subsequent ones.
Hence the two values of the next variable give disjoint intervals for the value of the remaining sum,
so at most one of the two branches is undecided at every step, and the tree on this branch has at most $N+1$ leaves.

(b) We choose $\sigma_1,\sigma_2,\ldots,\sigma_N$ in this order.
For every $h$, we put $i$ into $B_h$ if $\varphi_{h,i}(\sigma_i)\neq0$ and $|\varphi_{h,i}(\sigma_i)|$ is within a factor of four of some $|\varphi_{h,i'}(\sigma_{i'})|\neq0$ with $i'<i$;
for a fixed earlier value, at most $K$ choices of $\sigma_i$ cause such a collision.
Let $b_h$ be the size of $B_h$ so far, and choose $\sigma_i$ minimizing $\sum_h2^{b_h}$ after the step;
averaging over the $|R|$ choices shows that at the end
\[
\sum_h2^{|B_h|}\ \le\ M\prod_{i=1}^N\left(1+\frac{K(i-1)}{|R|}\right)\ \le\ M\exp\left(\frac{KN(N-1)}{2|R|}\right)\ <\ 2M.
\]
Two indices outside $B_h$ with nonzero values have values more than a factor of four apart, since otherwise the later one would be in $B_h$.
Every step compares polynomially many rationals of polynomial bit size.
The last statement follows from (a) with $B=B_h$, since $2^{|B_h|}<2M$.
\end{proof}

We translate refutations into {\resinfty} through derivations of the following kind.
Let $y_1,\ldots,y_N$ be Boolean variables.
A \emph{tree predicate} is a Boolean function of $y\in\{0,1\}^N$ given by a decision tree;
we write it as the DNF of the accepting paths of its tree, and its negation as the DNF of the rejecting paths
(the variables $y_i$ are tree predicates with one-query trees).
A \emph{predicate derivation} from a CNF $F$ is a sequence of disjunctions (viewed as sets) of tree predicates and their negations, each of which
is a clause of $F$, or an axiom with a constant number of disjuncts that is true for every $y\in\{0,1\}^N$,
or follows from earlier lines by weakening or by a cut on a tree predicate $A$, which derives $\Gamma$ from $\Gamma\lor A$ and $\Gamma\lor\neg A$.
(We say ``tree predicates'' to distinguish them from the atoms of {\reslp} and {\rescp}, which are linear inequalities.)
\begin{lemma}\label{lem:trees-to-res}
Let $F$ be a CNF in the variables $y_1,\ldots,y_N$, and consider a predicate derivation from $F$ in which every tree has at most $\ell$ leaves.
Then the DNFs of its lines have a {\resinfty} derivation from $F$ of size polynomial in the size of the predicate derivation, $\ell$ and $N$.
\end{lemma}
\begin{proof}
For an axiom, query the trees of its tree predicates one after another, pruning the inconsistent paths; at every leaf $C$ of the combined tree,
some disjunct of the axiom is true, so its DNF has a conjunction $U$ contained in the path $C$;
derive $U\lor\neg U$, weaken it to $\neg C$ plus the translated axiom, and eliminate the path conditions by cuts on literals, from the leaves up.
For a cut on a tree predicate, query its tree: at a rejecting leaf $C$, every accepting conjunction $U$ contradicts $C$, so $\neg U\lor\neg C$ is a weakening of a tautology $l\lor\neg l$,
and we cut all accepting conjunctions out of the positive premise under the path condition $C$; the accepting leaves are treated symmetrically with the negative premise;
then we weaken to the common context and eliminate the path conditions.
The clauses of $F$ and the weakenings need no simulation.
\end{proof}

\begin{lemma}\label{lem:php-tree}
Let $F_n$ be the 3-CNF obtained from the pigeonhole principle $\PHP_n^{n+1}$ by the standard reduction to 3-CNF:
every pigeon clause $x_1\lor\cdots\lor x_m$ is replaced by the clauses $x_1\lor x_2\lor g_1$, $\neg g_1\lor x_3\lor g_2$, \ldots, $\neg g_{m-3}\lor x_{m-1}\lor x_m$
with new variables $g_1,\ldots,g_{m-3}$. It has $N=O(n^2)$ variables.
Every {\resinfty} refutation of $F_n$ has size $2^{n^{\Omega(1)}}$.
\end{lemma}
\begin{proof}
A {\resinfty} refutation of $F_n$ translates with a polynomial overhead into a bounded-depth Frege refutation of $F_n$;
substituting $x_{k+2}\lor\cdots\lor x_m$ for every new variable $g_k$ of a split pigeon clause $x_1\lor\cdots\lor x_m$,
we obtain a constant-depth Frege refutation of the original formula $\PHP_n^{n+1}$ of polynomially larger size
(the substituted clauses are the pigeon clauses or tautologies with short bounded-depth derivations).
By the lower bound of \cite{PBI93,KPW95}
(see also \cite[Theorem 15.3.1]{Kra19}),
its size is $2^{n^{\Omega(1)}}$.
\end{proof}

\subsubsection{Proof of the lower bound for CNFs without the Boolean box axioms}\label{sec:nobox-proof}
Let $F$ be a 3-CNF in the variables $y_1,\ldots,y_N$, and put $T=100(N+1)^2$ and $D=2T+3$.
For a variable $z$ and $d\ge0$, a \emph{doubling chain} on $z$ consists of new variables $z_{j,a}$ ($0\le j\le d$, $a\in\{0,1\}$) and the clauses
\[
\neg z_{0,a}\lor z,\qquad\neg z_{j,a}\lor z_{j-1,0}\lor z_{j-1,1}\quad(1\le j\le d);
\]
we denote its variable $z_{d,0}$ by $H_d(z)$, and every occurrence of $H_d(\cdot)$ below has its own chain.
In the Boolean case this chain ensures that if $z$ is false, then all the variables in the chain are false. 
Resolution derives $\neg H_d(z)\lor z$ from these axioms in $O(d)$ steps,
while the inequalities $z_{0,a}\le z$ and $z_{j,a}\le z_{j-1,0}+z_{j-1,1}$ of the chain hold for $z_{j,a}=2^jz$ and every integer $z$.
In the following picture of a doubling chain, the arrows from $u$ to $v$ and to $v'$ stand for the clause $\neg u\lor v\lor v'$,
the arrows from $z_{0,a}$ to $z$ stand for the clauses $\neg z_{0,a}\lor z$, and the bottom row shows the upper bounds $z_{j,a}\le2^jz$ implied by the inequalities of the chain (without the Boolean box axioms).
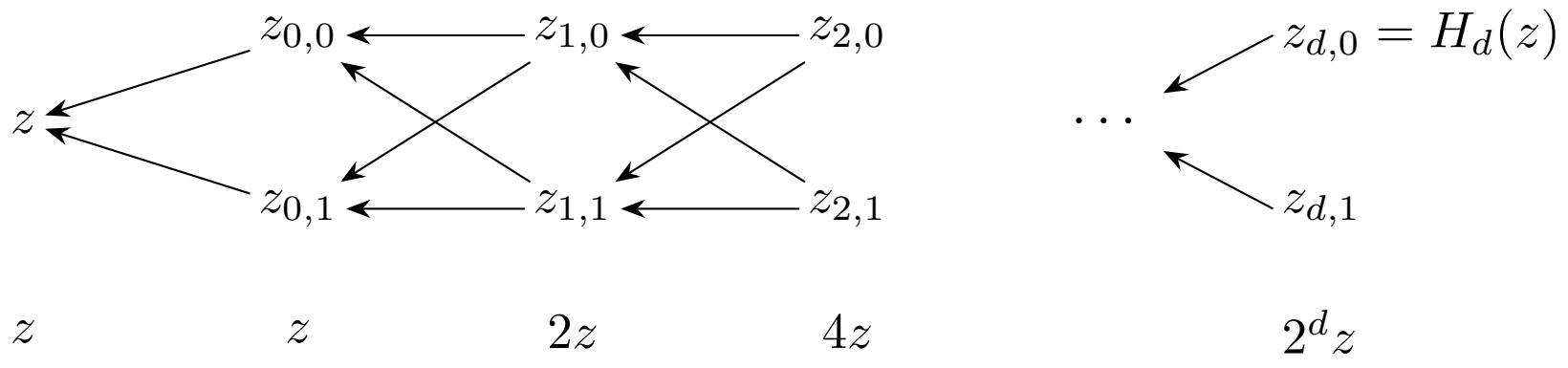
\begin{center}
\begin{tikzpicture}[x=1.9cm, y=1.0cm, v/.style={font=\small, inner sep=1.5pt}, imp/.style={->, >=Stealth, thin}]
\node[v] (z) at (0,0) {$z$};
\foreach \j/\x in {0/1, 1/2, 2/3} {
  \node[v] (n\j0) at (\x,0.6) {$z_{\j,0}$};
  \node[v] (n\j1) at (\x,-0.6) {$z_{\j,1}$};
}
\node[v, anchor=west] (nd0) at (4.55,0.6) {$z_{d,0}=H_d(z)$};
\node[v, anchor=west] (nd1) at (4.55,-0.6) {$z_{d,1}$};
\node at (3.95,0) {$\cdots$};
\draw[imp] (n00) -- (z); \draw[imp] (n01) -- (z);
\foreach \j/\i in {1/0, 2/1} {
  \draw[imp] (n\j0) -- (n\i0); \draw[imp] (n\j0) -- (n\i1);
  \draw[imp] (n\j1) -- (n\i0); \draw[imp] (n\j1) -- (n\i1);
}
\draw[imp] (nd0.west) -- (4.15,0.2); \draw[imp] (nd1.west) -- (4.15,-0.2);
\foreach \x/\val in {0/z, 1/z, 2/2z, 3/4z} { \node[v] at (\x,-1.45) {$\val$}; }
\node[v, anchor=west] at (4.55,-1.45) {$2^dz$};
\end{tikzpicture}
\end{center}
The 3-CNF $G(F)$ consists of the following clauses, for all $1\le i\le N$ and $1\le j\le T$:
\begin{itemize}
\item the \emph{translated clauses}: the clauses of $F$ with every literal $y_i$ replaced by a new variable $P_i$ and every literal $\neg y_i$ replaced by a new variable $Q_i$;
\item the clause $P_i\lor Q_i$ and, with new variables $R_{ij}$, $S_{ij}$ and $t_{ij}$, the clauses
\[
\neg P_i\lor H_j(R_{ij}),\qquad\neg Q_i\lor H_j(S_{ij}),\qquad\neg R_{ij}\lor\neg S_{ij}\lor H_D(t_{ij});
\]
\item the clause $\bigvee_{j=1}^T\neg t_{ij}$, split into 3-clauses with new variables as in Lemma~\ref{lem:php-tree};
\item the clauses $\neg u\lor\neg v$ and $W\lor u\lor v$ for $W\in\{P_i,Q_i\}$, with two new variables $u$ and $v$; the sum of their inequalities is $W\ge0$.
\end{itemize}
Resolution derives $\neg P_i\lor R_{ij}$, $\neg Q_i\lor S_{ij}$ and $\neg R_{ij}\lor\neg S_{ij}\lor t_{ij}$, hence $\neg P_i\lor\neg Q_i\lor t_{ij}$,
and then, using the split clause, $\neg P_i\lor\neg Q_i$, all in polynomial size.
Therefore $G(F)$ is unsatisfiable if $F$ is; conversely, a satisfying assignment of $F$ extends to $G(F)$
by $P_i=R_{ij}=y_i$, $Q_i=S_{ij}=1-y_i$, $t_{ij}=0$, $u=1$ and $v=0$, giving all variables of a chain the value of its base variable and every new variable of a split clause the value of the disjunction that it replaces.

If $F$ is unsatisfiable, the translation of $G(F)$ into inequalities without the Boolean box axioms has no integer solutions.
Indeed, in an integer solution, make a variable true iff its value is at least $1$.
Recall that a clause $l_1\lor\cdots\lor l_k$ is encoded by $l_1+\cdots+l_k\ge1$, with a negative literal $\neg x$ written as $1-x$ (Section~\ref{sec:linear}).
Hence a false literal contributes at most $0$ and a true literal contributes at least $1$,
so ``rounding'' integers as stated produces a satisfying assignment of $G(F)$, which does not exist.
\begin{theorem}\label{th:nobox-equiv}
Let $F$ be an unsatisfiable 3-CNF.
\begin{enumerate}
\item A daglike {\rescp} refutation of $G(F)$ without the Boolean box axioms that has $s$ lines yields a {\resinfty} refutation of $F$ of size $(s+|F|)^{O(1)}$,
even if the axioms $0\le x\le2^{3T+3}$ are added for all variables $x$.
\item A {\resinfty} refutation of $F$ of size $s$ yields a daglike {\ureslp} refutation of $G(F)$ without the Boolean box axioms of size $(s+|F|)^{O(1)}$.
\end{enumerate}
In particular, the minimal size of {\resinfty} refutations of $F$,
the minimal size of daglike {\ureslp} refutations of $G(F)$ without the Boolean box axioms,
and the minimal number of lines of daglike {\rescp} refutations of $G(F)$ without these axioms are polynomially related, up to polynomial factors in $|F|$.
\end{theorem}
\begin{proof}
\emph{The truth encodings.}
We first define the integer points at which we evaluate a refutation of $G(F)$:
for every choice $\sigma$ of the truth encodings, the point $\rho_\sigma(y)$ encodes the assignment $y$ of $F$ and satisfies all inequalities of $G(F)$
except the translations of the clauses of $F$ that $y$ falsifies;
later, Lemma~\ref{lem:scales} chooses $\sigma$ so that every inequality of the refutation, evaluated at $\rho_\sigma(y)$,
becomes a function of $y$ computed by a small decision tree.
For $\sigma\in\{1,\ldots,T\}^N$ and $y\in\{0,1\}^N$, let $\rho_\sigma(y)$ be the integer point with the following values, where $h=\sigma_i$ and $B=4^T$:
\[
P_i=2^hy_i,\quad Q_i=2^h(1-y_i),\quad t_{ij}=[j\neq h],\quad R_{ij}=2Bt_{ij}+d_{hj}y_i,\quad S_{ij}=2Bt_{ij}+d_{hj}(1-y_i),
\]
where $d_{hj}=4^h+1-2^{h+j}$; every variable $z_{j,a}$ of a chain on $z$ has the value $2^jz$, every new variable of a split clause has the value of the disjunction that it replaces, $u=1$ and $v=0$.

With these values, the clauses with $H_j(\cdot)$ say that $P_i\le2^jR_{ij}$, $Q_i\le2^jS_{ij}$ and $R_{ij}+S_{ij}\le1+2^Dt_{ij}$.
For $j=h$, we have $d_{hh}=1$, $R_{ih}=y_i$ and $S_{ih}=1-y_i$, and these inequalities hold with equality;
for $j\neq h$, we have $|d_{hj}|\le B$, hence $B\le R_{ij},S_{ij}\le3B$, and the inequalities hold since $2^h\le B$ and $6B<2^D$.
The other auxiliary clauses clearly hold, and a translated clause holds at $\rho_\sigma(y)$ iff the corresponding clause of $F$ is true at $y$,
since a true literal contributes $2^h\ge1$ and a false literal contributes $0$.
All values are nonnegative integers not exceeding $2^{3T+3}$.

The coefficient of $y_i$ in every coordinate of $\rho_\sigma(y)$ has the form $a2^{\sigma_i}+b(4^{\sigma_i}+1)$, where $a$ and $b$ do not depend on $\sigma$
(for $R_{ij}$, $a=-2^j$ and $b=1$, and the chains multiply such coefficients by fixed powers of two).
Therefore the value at $\rho_\sigma(y)$ of every affine function of the variables of $G(F)$ has the form $\beta(\sigma)+\sum_i\varphi_i(\sigma_i)y_i$
with $\varphi_i(\sigma)=a_i2^\sigma+b_i(4^\sigma+1)$, as in Lemma~\ref{lem:scales}.
Such functions $\varphi(\sigma)=a2^\sigma+b(4^\sigma+1)$ satisfy the assumption of Lemma~\ref{lem:scales}(b) with $K=16$ on positive integers:
put $p_\sigma=|a|2^\sigma$ and $q_\sigma=|b|(4^\sigma+1)$; for $\sigma\ge1$, both sequences grow by factors of at least two at each step (unless they vanish),
and $q_\sigma/p_\sigma$ grows by a factor of $(4^{\sigma+1}+1)/(2(4^\sigma+1))>3/2$.
If $p_\sigma\ge2q_\sigma$, then $p_\sigma/2\le|\varphi(\sigma)|\le3p_\sigma/2$, so $w/4\le|\varphi(\sigma)|\le4w$ implies $w/6\le p_\sigma\le8w$, which holds for at most six values of $\sigma$ since $48<2^6$;
the case $q_\sigma\ge2p_\sigma$ is symmetric, and $1/2<q_\sigma/p_\sigma<2$ holds for at most four values of $\sigma$.
(If we put $R_{ij}=0$ for $j\neq \sigma_i$, the combination $\sum_jR_{ij}$ would be equal to $y_i$ for all truth encodings; the values $d_{hj}$ prevent this.)

\emph{From {\rescp} to {\resinfty}.} Consider a refutation with $s$ lines.
Weakenings and splits {\INT} may introduce variables that do not occur in $G(F)$; we set them to $0$.
We keep in every line only the inequalities that occur in the axioms used or are derived by additions and roundings (outside the context);
there are at most $2s$ of them, and we still have a derivation:
if a premise loses its ``active'' inequality, it becomes a subset of the context of the conclusion, which then follows by weakening.
We may assume that the premises of every addition are distinct lines: equal premises are merged by adding their multipliers,
and if the active inequality of a premise also belongs to its context, the conclusion is a weakening of this premise.
Splitting every addition into additions of two lines, we obtain a derivation in which at most $M=O(s^2)$ inequalities occur.

By Lemma~\ref{lem:scales} with $K=16$ and $R=\{1,\ldots,T\}$, we choose $\sigma$ so that each of these inequalities, evaluated at $\rho_\sigma(y)$,
is computed by a decision tree with at most $2M(N+1)$ leaves; we use the inequalities as tree predicates in Lemma~\ref{lem:trees-to-res}.
The auxiliary inequalities of $G(F)$, the axioms $0\le x\le2^{3T+3}$ and the splits {\INT} are true at $\rho_\sigma(y)$ for every $y\in\{0,1\}^N$,
since $\rho_\sigma(y)$ is an integer point that satisfies the auxiliary clauses.
A translated clause $A_C$ follows from the clause $C$ of $F$ and the valid axioms $\neg l\lor A_C$ ($l\in C$) by cuts on literals.
An addition of the active inequalities $A$ and $B$ with the result $H$ is simulated by the valid axiom $\neg A\lor\neg B\lor H$ and two cuts,
and a rounding of $A$ to $H$ by the axiom $\neg A\lor H$, which is valid since $\rho_\sigma(y)$ is an integer point, and a cut.
A false constant has no accepting paths, so removing it does not change the translation of a line.
Lemma~\ref{lem:trees-to-res} now gives a {\resinfty} refutation of $F$ of size $(s+|F|)^{O(1)}$.

\emph{From {\resinfty} to {\ureslp}.} From a clause inequality $\sum_{l\in C}l\ge1$, we derive the disjunction of the inequalities $l\ge1$ ($l\in C$):
in this context, add to it the disjuncts $-l\ge0$ of the splits {\BOOL} and remove $-1\ge0$.
Then a resolution step is a cut on a split {\BOOL}.
In this way, we derive $(P_i\le0)\lor(Q_i\le0)$; we also have $P_i+Q_i\ge1$, $P_i\ge0$ and $Q_i\ge0$.
Put $c(y_i)=Q_i$ and $c(\neg y_i)=P_i$, represent a conjunction $U$ of literals by the inequality $a_U\le0$, where $a_U=\sum_{l\in U}c(l)$,
and a DNF by the disjunction of these inequalities; we may assume that the {\resinfty} refutation contains only the variables of $F$.
For a clause $C$ of $F$, the translated clause is $\sum_{l\in C}c(\neg l)\ge1$; we add to it the inequalities $c(\neg l)\le0$ ($l\in C$)
in the context $\bigvee_{l\in C}(c(l)\le0)$ and remove $-1\ge0$.
The axiom $U\lor\neg U$ follows by adding the inequalities $c(l)\le0$ ($l\in U$) in the context $\bigvee_{l\in U}(c(\neg l)\le0)$.
A conjunction introduction is an addition, where repeated summands are removed using $c(l)\ge0$.
A cut on $U$ removes the disjuncts $c(\neg l)\le0$ ($l\in U$) of its second premise one by one:
the sum of $a_U\le0$ (the first premise), $c(\neg l)\le0$, $a_U-c(l)\ge0$ and $c(l)+c(\neg l)\ge1$ is $-1\ge0$.
All coefficients are $0$ and $\pm1$.
The last statement of the theorem follows, since {\ureslp} is a subsystem of {\rescp} (the axiom {\BOOL} is an instance of {\INT})
and a refutation has at most as many lines as its size.
\end{proof}

\begin{theorem}\label{th:nobox}
There are explicit unsatisfiable 3-CNFs $G_n$ of size $L$ such that 
the translation of $G_n$ to inequalities \emph{without the Boolean box axioms} has no integer solutions,
but every daglike {\rescp} refutation of $G_n$ (without these axioms)
has $2^{L^{\Omega(1)}}$ lines, regardless of the coefficients,
even if the axioms $x\ge0$ are kept for all variables.
With the Boolean box axioms (in fact, with the axioms $x\le1$ for some of the variables), $G_n$ has polynomial-size {\ucp} refutations.
\end{theorem}
\begin{proof}
Let $F_n$ be the 3-CNF of Lemma~\ref{lem:php-tree}, with $N=O(n^2)$ variables, and put $G_n=G(F_n)$.
It has $O(NT^2)$ clauses with $T=O(n^4)$, so its size is $L=O(n^{10}\log n)$.
By Lemma~\ref{lem:php-tree}, {\resinfty} refutations of $F_n$ have size $2^{n^{\Omega(1)}}$,
and the first part of Theorem~\ref{th:nobox-equiv} translates this lower bound to {\rescp}.

The {\ucp} upper bound is easy. We use the axioms $x\le1$ for the variables of the chains.
In a chain on $z$, we derive $z_{j,a}\le z$ by induction on $j$: the clause inequality and the induction hypothesis give $z_{j,a}\le2z$;
adding $z_{j,a}\le1$ gives $2(z_{j,a}-z)\le1$, and rounding gives $z_{j,a}\le z$.
Hence the clauses with $H_j(\cdot)$ give $P_i\le R_{ij}$, $Q_i\le S_{ij}$ and $R_{ij}+S_{ij}\le1+t_{ij}$,
and adding the inequalities of the split clause gives $\sum_j(1-t_{ij})\ge1$.
Therefore $T(P_i+Q_i)\le T+\sum_jt_{ij}\le2T-1$, and rounding gives $P_i+Q_i\le1$;
together with $P_i+Q_i\ge1$, $P_i\ge0$ and $Q_i\ge0$, we have $Q_i=1-P_i$ and $0\le P_i\le1$.
Thus the translated clauses become the clause inequalities of $F_n$ in the variables $P_i$, and the Boolean box axioms for them are derived.
Adding the inequalities of the split pigeon clauses gives the pigeon inequalities $\sum_qx_{pq}\ge1$.
For a hole $q$, the inequality $\sum_{p\le k}x_{pq}\le1$ follows by induction on $k\ge2$:
the sum of $k-2$ copies of the inequality for $k-1$ and of the inequalities $x_{pq}+x_{kq}\le1$ ($p<k$) is $(k-1)\sum_{p\le k}x_{pq}\le2k-3$, and we round it.
The sum of all pigeon and hole inequalities is $0\ge1$. All coefficients are polynomial in $n$.
\end{proof}

The inequalities of $G_n$ have nonnegative rational solutions: put $P_i=Q_i=1$, $R_{ij}=S_{ij}=1/2$, $t_{ij}=0$, $u=1$ and $v=0$,
give the new variables of the split clauses the value $1$, and put $z_{j,a}=2^jz$ in the chains.
Thus the integrality of the variables is essential in Theorem~\ref{th:nobox}.

\section{Further research}\label{sec:open}
Proving superpolynomial lower bounds on the size of unary daglike {\dualpc} refutations of CNFs
(equivalently, of unary daglike {\rescp} refutations of CNFs, by Theorem~\ref{th:equiv}) remains the frontier question (cf.\ \cite[Section 22.2]{Kra19}).

\section*{Acknowledgements}
We are grateful to Dmitry Itsykson and Dmitry Sokolov for fruitful discussions.
The first author would like to thank the Isaac Newton Institute for Mathematical Sciences, Cambridge,
for support and hospitality during the programme `Logical Foundations of Complexity Theory',
where part of the work on this paper was undertaken, and for the friendly atmosphere of the workshop LFCW03 in the framework of this programme.
This event was supported by EPSRC grant EP/Z000580/1.

\mathcode`l=\standardl
\newcommand{\etalchar}[1]{$^{#1}$}

\mathcode`l=\ell

%


\begin{thebibliography}{LMM{\etalchar{+}}22}

\bibitem[ABE02]{ABE02}
A.~Atserias, M.~L.~Bonet, and J.~L.~Esteban.
\newblock Lower bounds for the weak pigeonhole principle and random formulas beyond resolution.
\newblock {\em Information and Computation}, 176(2):136--152, 2002.

\bibitem[ABG26]{ABG26}
M.~Akian, A.~B{\'e}reau, and S.~Gaubert.
\newblock The {N}ullstellensatz and {P}ositivstellensatz for sparse tropical polynomial systems.
\newblock {\em Foundations of Computational Mathematics}, 26(3):1587--1633, 2026.

\bibitem[ABSRW02]{ABSRW02}
M.~Alekhnovich, E.~Ben-Sasson, A.~A.~Razborov, and A.~Wigderson.
\newblock Space complexity in propositional calculus.
\newblock {\em SIAM Journal on Computing}, 31(4):1184--1211, 2002.

\bibitem[AGG12]{AGG12}
M.~Akian, S.~Gaubert, and A.~Guterman.
\newblock Tropical polyhedra are equivalent to mean payoff games.
\newblock {\em International Journal of Algebra and Computation}, 22(1):1250001, 2012.

\bibitem[AGH25]{AGH25}
Y.~Alekseev, D.~Grigoriev, and E.~A.~Hirsch.
\newblock Tropical proof systems: Between {R(CP)} and resolution.
\newblock In {\em STACS 2025}, volume 327 of {\em LIPIcs}, pages 8:1--8:20, 2025.
\newblock Full version: \emph{Tropical proof systems}, Technical Report TR24-072 (revision~1), Electronic Colloquium on Computational Complexity, 2024.

\bibitem[AGHT24]{AGHT}
Y.~Alekseev, D.~Grigoriev, E.~A.~Hirsch, and I.~Tzameret.
\newblock Semialgebraic proofs, {IPS} lower bounds, and the $\tau$-conjecture: Can a natural number be negative?
\newblock {\em SIAM Journal on Computing}, 53(3):648--700, 2024.

\bibitem[AGI{\etalchar{+}}26]{AGI+26}
Y.~Alekseev, S.~Gryaznov, D.~Itsykson, T.~Pitassi, R.~Robere, and I.~Tzameret.
\newblock Hard instances for strong semantic proof systems: {CNF}s for depth-four {PC} and deep instances for {AC}$^0[2]$-{F}rege.
\newblock Technical Report TR26-316, Electronic Colloquium on Computational Complexity, 2026.

\ifaiappendix %
\bibitem[ALW14]{ALW14}
A.~Abboud, K.~Lewi, and R.~Williams.
\newblock Losing weight by gaining edges.
\newblock In {\em ESA 2014}, volume 8737 of {\em LNCS}, pages 1--12. Springer, 2014.
\fi

\bibitem[ANO{\etalchar{+}}12]{Abio12}
I.~Ab\'{\i}o, R.~Nieuwenhuis, A.~Oliveras, E.~Rodr\'{\i}guez-Carbonell, and V.~Mayer-Eichberger.
\newblock A new look at {BDD}s for pseudo-{B}oolean constraints.
\newblock {\em Journal of Artificial Intelligence Research}, 45:443--480, 2012.

\bibitem[AO19]{AO19}
A.~Atserias and J.~Ochremiak.
\newblock Proof complexity meets algebra.
\newblock {\em ACM Transactions on Computational Logic}, 20(1), article 1, 2019.

\bibitem[AS08]{AS08}
N.~Alon and J.~H.~Spencer.
\newblock {\em The Probabilistic Method}.
\newblock Wiley, 3rd edition, 2008.

\bibitem[BC96]{BC96}
S.~R.~Buss and P.~Clote.
\newblock Cutting planes, connectivity, and threshold logic.
\newblock {\em Archive for Mathematical Logic}, 35(1):33--62, 1996.

\bibitem[BCC93]{BCC93}
E.~Balas, S.~Ceria, and G.~Cornu{\'e}jols.
\newblock A lift-and-project cutting plane algorithm for mixed 0-1 programs.
\newblock {\em Mathematical Programming}, 58:295--324, 1993.

\ifaiappendix %
\bibitem[BDG17]{BDG17}
M.~Bodur, S.~Dash, and O.~G\"unl\"uk.
\newblock A new lift-and-project operator.
\newblock {\em European Journal of Operational Research}, 257:420--428, 2017.
\fi

\bibitem[BE17]{BE17}
A.~Bertram and R.~Easton.
\newblock The tropical {N}ullstellensatz for congruences.
\newblock {\em Advances in Mathematics}, 308:36--82, 2017.

\bibitem[BFI{\etalchar{+}}18]{Stabbing}
P.~Beame, N.~Fleming, R.~Impagliazzo, A.~Kolokolova, D.~Pankratov, T.~Pitassi, and R.~Robere.
\newblock Stabbing planes.
\newblock In {\em ITCS 2018}, volume~94 of {\em LIPIcs}, pages 10:1--10:20, 2018.
\newblock Full version: arXiv:1710.03219v3, 2023.

\ifaiappendix %
\bibitem[BG01]{BG01}
M.~L.~Bonet and N.~Galesi.
\newblock Optimality of size-width tradeoffs for resolution.
\newblock {\em Computational Complexity}, 10(4):261--276, 2001.
\fi

\bibitem[BGIP01]{BGIP01}
S.~Buss, D.~Grigoriev, R.~Impagliazzo, and T.~Pitassi.
\newblock Linear gaps between degrees for the polynomial calculus modulo distinct primes.
\newblock {\em Journal of Computer and System Sciences}, 62(2):267--289, 2001.

\ifaiappendix %
\bibitem[BHP10]{BHP10}
P.~Beame, T.~Huynh, and T.~Pitassi.
\newblock Hardness amplification in proof complexity.
\newblock In {\em STOC 2010}, pages 87--96. ACM, 2010.
\fi

\ifaiappendix %
\bibitem[BPS07]{BPS07}
P.~Beame, T.~Pitassi, and N.~Segerlind.
\newblock Lower bounds for {L}ov\'asz--{S}chrijver systems and beyond follow from multiparty communication complexity.
\newblock {\em SIAM Journal on Computing}, 37(3):845--869, 2007.
\fi

\bibitem[Bra26]{Bra26}
K.~Braun.
\newblock An exponential lower bound for the bit pigeonhole principle in resolution over parities.
\newblock arXiv:2609.23015v2, 2026.

\bibitem[Bro87]{Bro87}
W.~D.~Brownawell.
\newblock Bounds for the degrees in the {N}ullstellensatz.
\newblock {\em Annals of Mathematics}, 126(3):577--591, 1987.

\bibitem[CCT87]{CCT87}
W.~Cook, C.~R.~Coullard, and G.~Tur{\'{a}}n.
\newblock On the complexity of cutting-plane proofs.
\newblock {\em Discrete Applied Mathematics}, 18(1):25--38, 1987.

\bibitem[Chv73]{Chv73}
V.~Chv{\'a}tal.
\newblock Edmonds polytopes and a hierarchy of combinatorial problems.
\newblock {\em Discrete Mathematics}, 4(4):305--337, 1973.

\bibitem[CR79]{CR79}
S.~A.~Cook and R.~A.~Reckhow.
\newblock The relative efficiency of propositional proof systems.
\newblock {\em The Journal of Symbolic Logic}, 44(1):36--50, 1979.

\bibitem[Das05]{Das05}
S.~Dash.
\newblock Exponential lower bounds on the lengths of some classes of branch-and-cut proofs.
\newblock {\em Mathematics of Operations Research}, 30(3):678--700, 2005.

\bibitem[dOOP17]{OP17}
M.~de~Oliveira Oliveira and P.~Pudl\'ak.
\newblock Representations of monotone {B}oolean functions by linear programs.
\newblock In {\em CCC 2017}, volume 79 of {\em LIPIcs}, pages 3:1--3:14, 2017.

\ifaiappendix %
\bibitem[dRNV16]{RNV16}
S.~F.~de~Rezende, J.~Nordstr\"om, and M.~Vinyals.
\newblock How limited interaction hinders real communication (and what it means for proof and circuit complexity).
\newblock In {\em FOCS 2016}, pages 295--304. IEEE, 2016.
\fi

\bibitem[dRV25]{RV25}
S.~F.~de~Rezende and M.~Vinyals.
\newblock Lifting with colourful sunflowers.
\newblock In {\em CCC 2025}, volume 339 of {\em LIPIcs}, pages 36:1--36:19, 2025.

\bibitem[FGI{\etalchar{+}}21]{Stabbing2}
N.~Fleming, M.~G{\"{o}}{\"{o}}s, R.~Impagliazzo, T.~Pitassi, R.~Robere, L.-Y.~Tan, and A.~Wigderson.
\newblock On the power and limitations of branch and cut.
\newblock In {\em CCC 2021}, volume 200 of {\em LIPIcs}, pages 6:1--6:30, 2021.

\bibitem[GGKS20]{GGKS20}
A.~Garg, M.~G\"o\"os, P.~Kamath, and D.~Sokolov.
\newblock Monotone circuit lower bounds from resolution.
\newblock {\em Theory of Computing}, 16(13):1--30, 2020. Preliminary version in STOC 2018.

\bibitem[GHP02]{GHP02}
D.~Grigoriev, E.~A.~Hirsch, and D.~V.~Pasechnik.
\newblock Complexity of semialgebraic proofs.
\newblock {\em Moscow Mathematical Journal}, 2(4):647--679, 2002.

\bibitem[Gom58]{Gom58}
R.~E.~Gomory.
\newblock Outline of an algorithm for integer solutions to linear programs.
\newblock {\em Bulletin of the American Mathematical Society}, 64(5):275--278, 1958.

\bibitem[GP15]{GrPo15}
D.~Grigoriev and V.~V.~Podolskii.
\newblock Complexity of tropical and min-plus linear prevarieties.
\newblock {\em Computational Complexity}, 24(1):31--64, 2015.

\ifipsappendix
\bibitem[GP18a]{GrPo18}
\else
\bibitem[GP18]{GrPo18}
\fi
D.~Grigoriev and V.~V.~Podolskii.
\newblock Tropical effective primary and dual {N}ullstellens{\"{a}}tze.
\newblock {\em Discrete and Computational Geometry}, 59(3):507--552, 2018.

\ifipsappendix
\bibitem[GP18b]{GP18}
J.~A.~Grochow and T.~Pitassi.
\newblock Circuit complexity, proof complexity, and polynomial identity testing: The ideal proof system.
\newblock {\em Journal of the ACM}, 65(6), article 37, 2018.
\fi

\bibitem[GP24]{GlasserPfetsch24}
M.~Gl{\"{a}}ser and M.~E.~Pfetsch.
\newblock Sub-exponential lower bounds for branch-and-bound with general disjunctions via interpolation.
\newblock In {\em SODA 2024}, pages 3747--3764. SIAM, 2024.

\bibitem[Gri98]{Gri98}
D.~Grigoriev.
\newblock Tseitin's tautologies and lower bounds for {N}ullstellensatz proofs.
\newblock In {\em FOCS 1998}, pages 648--652. IEEE, 1998.

\bibitem[GV01]{GV01}
D.~Grigoriev and N.~Vorobjov.
\newblock Complexity of {N}ull- and {P}ositivstellensatz proofs.
\newblock {\em Annals of Pure and Applied Logic}, 113(1--3):153--160, 2001.

\bibitem[HK06]{HK06}
E.~A.~Hirsch and A.~Kojevnikov.
\newblock Several notes on the power of {G}omory--{C}hv\'atal cuts.
\newblock {\em Annals of Pure and Applied Logic}, 141(3):429--436, 2006.

\ifaiappendix %
\bibitem[HKKN09]{HKKN09}
E.~A.~Hirsch, A.~Kojevnikov, A.~S.~Kulikov, and S.~I.~Nikolenko.
\newblock Complexity of semialgebraic proofs with restricted degree of falsity.
\newblock {\em Journal on Satisfiability, Boolean Modeling and Computation}, 6(1--3):53--69, 2009.
\fi

\ifipsappendix
\bibitem[HLT26]{HLT26}
T.~Hakoniemi, N.~Limaye, and I.~Tzameret.
\newblock Hard {CNF} instances for ideal proof systems.
\newblock arXiv:2605.04544v1, 2026.
\fi

\ifaiappendix %
\bibitem[Hof96]{Hof96}
T.~Hofmeister.
\newblock A note on the simulation of exponential threshold weights.
\newblock In {\em Computing and Combinatorics (COCOON 1996)}, volume 1090 of {\em LNCS}, pages 136--141. Springer, 1996.
\fi

\ifaiappendix %
\bibitem[HP10]{HP10}
K.~A.~Hansen and V.~V.~Podolskii.
\newblock Exact threshold circuits.
\newblock In {\em CCC 2010}, pages 270--279. IEEE, 2010.
\fi

\ifaiappendix %
\bibitem[HP18]{HP18}
P.~Hrube{\v{s}} and P.~Pudl\'ak.
\newblock A note on monotone real circuits.
\newblock {\em Information Processing Letters}, 131:15--19, 2018.
\fi

\bibitem[HS25]{HS25}
C.~Hertrich and L.~Sering.
\newblock {ReLU} neural networks of polynomial size for exact maximum flow computation.
\newblock {\em Mathematical Programming}, 210(1--2):377--406, 2025.

\bibitem[HS26]{HS26}
E.~A.~Hirsch and D.~Sluch.
\newblock Further simulations between tropical and linear programming.
\newblock arXiv:2611.24548v1, 2026.

\bibitem[HS27]{HS27}
C.~Hertrich and M.~Stargalla.
\newblock Tropical circuits with scalar multiplication gates.
\newblock In {\em SODA 2027}, to appear.
\newblock Full version: arXiv:2607.11540v2, 2026.

\bibitem[IK07]{ItsyksonKojevnikov}
D.~M.~Itsykson and A.~A.~Kojevnikov.
\newblock Lower bounds on static {L}ov{\'a}sz--{S}chrijver calculus proofs for {T}seitin tautologies.
\newblock {\em Journal of Mathematical Sciences}, 145(3):4942--4952, 2007.
\newblock Translated from {\em Zapiski Nauchnykh Seminarov POMI}, 340:10--32, 2006.

\bibitem[IS20]{IS}
D.~Itsykson and D.~Sokolov.
\newblock Resolution over linear equations modulo two.
\newblock {\em Annals of Pure and Applied Logic}, 171(1), article 102722, 2020.

\bibitem[Its26]{Its}
D.~Itsykson.
\newblock Personal communication, December 12, 2026.

\bibitem[JM18]{JM18}
D.~Jo{\'o} and K.~Mincheva.
\newblock Prime congruences of additively idempotent semirings and a {N}ullstellensatz for tropical polynomials.
\newblock {\em Selecta Mathematica}, 24(3):2207--2233, 2018.

\bibitem[Juk23]{Jukna23}
S.~Jukna.
\newblock {\em Tropical Circuit Complexity: Limits of Pure Dynamic Programming}.
\newblock SpringerBriefs in Mathematics. Springer, 2023.

\bibitem[Koj07]{Koj07}
A.~Kojevnikov.
\newblock Improved lower bounds for tree-like resolution over linear inequalities.
\newblock In {\em SAT 2007}, volume 4501 of {\em LNCS}, pages 70--79. Springer, 2007.
\newblock Full version: Technical Report TR07-010 (revision~1), Electronic Colloquium on Computational Complexity, 2007.

\bibitem[KPW95]{KPW95}
J.~Kraj\'{\i}\v{c}ek, P.~Pudl\'ak, and A.~Woods.
\newblock An exponential lower bound to the size of bounded depth {F}rege proofs of the pigeonhole principle.
\newblock {\em Random Structures \& Algorithms}, 7(1):15--39, 1995.

\bibitem[Kra98]{Kra98}
J.~Kraj\'{\i}\v{c}ek.
\newblock Discretely ordered modules as a first-order extension of the cutting planes proof system.
\newblock {\em The Journal of Symbolic Logic}, 63(4):1582--1596, 1998.

\bibitem[Kra01]{Kra01}
J.~Kraj\'{\i}\v{c}ek.
\newblock On the weak pigeonhole principle.
\newblock {\em Fundamenta Mathematicae}, 170:123--140, 2001.

\bibitem[Kra19]{Kra19}
J.~Kraj\'{\i}\v{c}ek.
\newblock {\em Proof Complexity}, volume 170 of {\em Encyclopedia of Mathematics and Its Applications}.
\newblock Cambridge University Press, 2019.

\bibitem[Las01]{Las01}
J.~B.~Lasserre.
\newblock Global optimization with polynomials and the problem of moments.
\newblock {\em SIAM Journal on Optimization}, 11(3):796--817, 2001.

\bibitem[Lau03]{Lau03}
M.~Laurent.
\newblock A comparison of the {S}herali--{A}dams, {L}ov\'asz--{S}chrijver, and {L}asserre relaxations for 0-1 programming.
\newblock {\em Mathematics of Operations Research}, 28(3):470--496, 2003.

\ifaiappendix %
\bibitem[LMM{\etalchar{+}}22]{LMMPZ22}
S.~Lovett, R.~Meka, I.~Mertz, T.~Pitassi, and J.~Zhang.
\newblock Lifting with sunflowers.
\newblock In {\em ITCS 2022}, volume 215 of {\em LIPIcs}, pages 104:1--104:24, 2022.
\fi

\bibitem[Lov94]{Lov94}
L.~Lov\'asz.
\newblock Stable sets and polynomials.
\newblock {\em Discrete Mathematics}, 124:137--153, 1994.

\bibitem[LS91]{LS91}
L.~Lov\'asz and A.~Schrijver.
\newblock Cones of matrices and set-functions and 0-1 optimization.
\newblock {\em SIAM Journal on Optimization}, 1(2):166--190, 1991.

\bibitem[Maa97]{Maa97}
W.~Maass.
\newblock Bounds for the computational power and learning complexity of analog neural nets.
\newblock {\em SIAM Journal on Computing}, 26(3):708--732, 1997.

\ifaiappendix %
\bibitem[McC76]{McC76}
G.~P.~McCormick.
\newblock Computability of global solutions to factorable nonconvex programs: Part {I}---Convex underestimating problems.
\newblock {\em Mathematical Programming}, 10(1):147--175, 1976.
\fi

\bibitem[MH78]{MH78}
R.~Merkle and M.~Hellman.
\newblock Hiding information and signatures in trapdoor knapsacks.
\newblock {\em IEEE Transactions on Information Theory}, 24(5):525--530, 1978.

\ifipsappendix
\bibitem[MN24]{MN24}
M.~Mik\v{s}a and J.~Nordstr\"om.
\newblock A generalized method for proving polynomial calculus degree lower bounds.
\newblock {\em Journal of the ACM}, 71(6), article 37, 2024.
\fi

\bibitem[MPW02]{MPW02}
A.~Maciel, T.~Pitassi, and A.~Woods.
\newblock A new proof of the weak pigeonhole principle.
\newblock {\em Journal of Computer and System Sciences}, 64(4):843--872, 2002.

\bibitem[MR18]{MR18}
D.~Maclagan and F.~Rinc{\'o}n.
\newblock Tropical ideals.
\newblock {\em Compositio Mathematica}, 154(3):640--670, 2018.

\bibitem[PBI93]{PBI93}
T.~Pitassi, P.~Beame, and R.~Impagliazzo.
\newblock Exponential lower bounds for the pigeonhole principle.
\newblock {\em Computational Complexity}, 3:97--140, 1993.

\bibitem[PS12]{PS12}
T.~Pitassi and N.~Segerlind.
\newblock Exponential lower bounds and integrality gaps for tree-like {L}ov\'asz--{S}chrijver procedures.
\newblock {\em SIAM Journal on Computing}, 41(1):128--159, 2012.

\bibitem[PT21]{PartT21}
F.~Part and I.~Tzameret.
\newblock Resolution with counting: Dag-like lower bounds and different moduli.
\newblock {\em Computational Complexity}, 30(1), article 2, 2021.

\bibitem[Pud97]{Pud97}
P.~Pudl\'ak.
\newblock Lower bounds for resolution and cutting plane proofs and monotone computations.
\newblock {\em The Journal of Symbolic Logic}, 62(3):981--998, 1997.

\bibitem[Pud99]{Pud99}
P.~Pudl\'ak.
\newblock On the complexity of the propositional calculus.
\newblock In {\em Sets and Proofs}, volume 258 of {\em London Mathematical Society Lecture Note Series}, pages 197--218.
Cambridge University Press, 1999.

\ifaiappendix %
\bibitem[Pud03]{Pud03}
P.~Pudl\'ak.
\newblock On reducibility and symmetry of disjoint {NP} pairs.
\newblock {\em Theoretical Computer Science}, 295:323--339, 2003.
\fi

\bibitem[RT08]{RT08}
R.~Raz and I.~Tzameret.
\newblock Resolution over linear equations and multilinear proofs.
\newblock {\em Annals of Pure and Applied Logic}, 155(3):194--224, 2008.

\bibitem[SA90]{SA90}
H.~D.~Sherali and W.~P.~Adams.
\newblock A hierarchy of relaxations between the continuous and convex hull representations for zero-one programming problems.
\newblock {\em SIAM Journal on Discrete Mathematics}, 3(3):411--430, 1990.

\bibitem[SBI04]{SBI04}
N.~Segerlind, S.~Buss, and R.~Impagliazzo.
\newblock A switching lemma for small restrictions and lower bounds for $k$-DNF resolution.
\newblock {\em SIAM Journal on Computing}, 33(5):1171--1200, 2004.

\bibitem[Sch80]{Sch80}
A.~Schrijver.
\newblock On cutting planes.
\newblock {\em Annals of Discrete Mathematics}, 9:291--296, 1980.

\ifaiappendix %
\bibitem[Sok17]{Sok17}
D.~Sokolov.
\newblock Dag-like communication and its applications.
\newblock In {\em CSR 2017}, volume 10304 of {\em LNCS}, pages 294--307. Springer, 2017.
\fi

\bibitem[Sok20]{Sok20}
D.~Sokolov.
\newblock ({S}emi){A}lgebraic proofs over $\{\pm1\}$ variables.
\newblock In {\em STOC 2020}, pages 78--90. ACM, 2020.

\bibitem[Sok26]{Sok26}
D.~Sokolov.
\newblock Personal communications, December 2026.

\ifaiappendix %
\bibitem[Tam25]{Tam16}
S.~Tamaki.
\newblock A satisfiability algorithm for depth two circuits with a sub-quadratic number of symmetric and threshold gates.
\newblock In S.~Minato, T.~Uno, N.~Yasuda, T.~Horiyama, K.~Kawarabayashi, S.~Yamashita, and H.~Ono, editors,
{\em Algorithmic Foundations for Social Advancement: Recent Progress on Theory and Practice}, pages 307--326.
Springer, 2025.
\fi

\bibitem[Wig19]{Wig19}
A.~Wigderson.
\newblock {\em Mathematics and Computation: A Theory Revolutionizing Technology and Science}.
\newblock Princeton University Press, 2019.
%

\bibitem[ZNL18]{ZNL18}
L.~Zhang, G.~Naitzat, and L.-H.~Lim.
\newblock Tropical geometry of deep neural networks.
\newblock In {\em ICML 2018}, volume~80 of {\em PMLR}, pages 5824--5832, 2018.

\end{thebibliography}
\end{document}